\documentclass[preprint,12pt, 3p]{elsarticle}

\usepackage{amsmath}
\usepackage{amssymb}
\usepackage{mathrsfs}
\usepackage{hyperref}
\usepackage{bm}
\usepackage{accents}
\usepackage{xcolor}
\usepackage{graphicx}
\usepackage{wrapfig}
\usepackage[table]{xcolor}
\usepackage{color,soul}

\usepackage{float}
\usepackage{placeins}
\usepackage{algorithm}
\usepackage{algpseudocode}
\usepackage{tcolorbox}
\usepackage{algorithm}
\usepackage{algpseudocode}
\tcbuselibrary{breakable}

\newtcolorbox{codeboxraw}{%
  breakable,
  colback=gray!10,
  colframe=gray!10,
  boxrule=0pt,
  left=6pt,
  right=6pt,
  top=6pt,
  bottom=6pt
}

\usepackage{caption}

\newdefinition{rmk}{Remark}

\begin{document}

\begin{frontmatter}

\title{Phase-Boundary Kinetics in Architected Metamaterials: From Regularized Continuum to Macroscopic Response}

\author[1]{Sarvesh Joshi}
\author[1]{Nikolaos Bouklas\corref{cor1}}
\ead {nb589@cornell.edu}
\author[2]{Prashant K. Purohit}

\cortext[cor1]{Corresponding Author}

\address[1]{Sibley School of Mechanical and Aerospace Engineering, Cornell University, Ithaca, NY, USA\fnref{label1}}
\address[2]{Department Mechanical Engineering and Applied Mechanics, University of Pennsylvania, Philadelphia, PA, USA\fnref{label2}}

\begin{abstract}
Architected metamaterials and cellular solids often collapse by the propagation of localized fronts, which can be described as phase boundaries between a rarefied and a densified phase. Regularized continuum models capture such fronts as transition layers of finite width, but leave their kinetics implicit. We develop a procedure to extract the kinetic relation of the phase boundary, the dependence of its velocity on the driving force, from simulations of a gradient-enhanced model with viscous dissipation. The driving force is obtained from the configurational force balance of the regularized model, integrated between positions in the bulk phases on either side of the front, so that the fields are never evaluated within the transition layer, where the sharp-interface limits are not defined. The resulting estimator accounts exactly for the curvature of the front and the gradation of the material, and estimates its own discretization error. The procedure is applied to a laterally confined square and a quarter annulus, which differ in stress state and front geometry. In the square, where the stress is uniform, the driving force measured from the fields near the front agrees with that inferred independently from the macroscopic reaction force and the bulk energy, to within $10^{-3}$ at every load step over two decades of loading rate. On the curved front of the annulus, it agrees with the square to within $0.005$, whereas simpler estimators produce errors that would appear as a spurious dependence on the geometry. Both specimens follow the same threshold-linear kinetic relation over three decades of loading rate, with mobilities agreeing to within $2\%$, and the relation calibrated on either specimen predicts the other at loading rates not used in the calibration. 
\end{abstract}

\begin{keyword}
phase transition; phase-boundary kinetics; architected metamaterials, nonlocal models
\end{keyword}

\end{frontmatter}

\section{Introduction}

Architected metamaterials and cellular solids often collapse by the nucleation and propagation of localized bands. Under compression, honeycombs and foams deform nearly uniformly up to a limit load, after which crushing localizes in a narrow band of cells that spreads through the specimen at a nearly constant force, until densification \cite{gibson1997cellular, papka1994inplane}. In elastomeric foams, Lakes et al. \cite{lakes1993microbuckling} traced such banding to the non-monotonic force--deformation response of a single cell, and interpreted it through the stability theory of elastic continua. The same sequence of nucleation, front propagation and plateau characterizes multistable and phase-transitioning architectures \cite{restrepo2015phase}, the transition waves of bistable lattices \cite{nadkarni2014dynamics, nadkarni2016unidirectional, raney2016stable}, and the compression of fiber networks \cite{Purohit2019}. It closely parallels stress-induced martensitic transitions, in which transition fronts nucleate at an elevated stress and then propagate at a lower one \cite{shaw1995thermomechanical, shaw1997nucleation}. These observations suggest describing collapse as a phase transition between a rarefied and a densified phase, separated by a moving phase boundary. In such a description, the plateau of the macroscopic response is set by the stress at which the boundary moves, and its dependence on the loading rate is set by how fast the boundary can move.

The continuum theory of moving phase boundaries makes this precise. A non-convex stored energy admits coexisting phases \cite{ericksen1975equilibrium}, but the balance alone does not determine how a phase boundary moves \cite{james1980propagation}. The energy dissipated by a moving boundary is the product of its normal velocity and a driving force \cite{knowles1979dissipation, truskinovsky1982equilibrium, abeyaratne1990driving}, which is the jump of the normal component of the Eshelby stress, or energy-momentum tensor, across the boundary \cite{Eshelby1951, Eshelby1975, Gurtin2000}. The missing information is a constitutive law for the boundary itself, the {\it kinetic relation}, which gives the normal velocity as a function of the driving force. Without it, the balance laws and jump conditions admit many solutions for the same loading history, which differ in when new phases appear and in how fast the phase boundaries move. The kinetic relation, together with a nucleation criterion that specifies when a new phase appears, selects one of these solutions, so that the response to a given loading history is uniquely determined \cite{abeyaratne1990driving, abeyaratne1991kinetic, abeyaratne2006evolution}. In a sharp-interface model, the kinetic relation is an input, and it can be calibrated against experiments \cite{abeyaratne1991kinetic}.

Computational models of architected metamaterials, by contrast, rarely resolve phase boundaries as sharp interfaces. Models that resolve the architecture explicitly represent a front as the buckling or snapping of individual cells \cite{papka1994inplane, nadkarni2016unidirectional, frazier2017atomimetic, kochmann2017exploiting}, while gradient-enhanced and phase-field formulations replace the boundary by a transition layer of finite width, set by an internal length, and evolve it without tracking, with dissipation introduced through a viscosity \cite{triantafyllidis1996influence, zaiser2013strain, joshi2026instabilities}. The nonlocal continuum model of Joshi et al. \cite{joshi2026instabilities} is of this type: it captures limit loads, front propagation, densification and hysteresis in metastable architected metamaterials, and it has been extended to heterogeneous materials \cite{joshi2026influence}. In such models, the kinetic relation is not prescribed but implicit. It emerges from the viscosity of the phase change and the structure of the transition layer. For one-dimensional traveling waves in viscosity--capillarity models, this implied kinetic relation can be derived analytically \cite{slemrod1983admissibility, abeyaratne1991implications, truskinovsky1993kinks}. In phase-field models of solidification, thin-interface asymptotics relates the model parameters to a prescribed kinetic coefficient \cite{karma1998quantitative}. In general, however, the kinetics of a regularized model remains opaque. Agrawal and Dayal \cite{agrawal2015dynamic, agrawal2015dynamicII} identified this opacity as a central limitation of phase-field models, and reformulated the evolution so that the kinetics could be prescribed. One difficulty is that the driving force of a regularized model is not a single quantity: the variational derivative is large within the layer and vanishes away from it, so that the sharp-interface driving force must be recovered from the fields on either side. Moreover, the effective kinetics depends on how the layer is resolved numerically, with deviations of several percent for interfaces spanning a few grid points \cite{mecozzi2011quantitative}. Lattice models show that discreteness itself can produce kinetic thresholds and stick-slip motion of phase boundaries \cite{truskinovsky2003peierls, truskinovsky2005kinetics, truskinovsky2008dynamics}, and similar behavior arises in continuum models with viscous regularization \cite{vainchtein1999hysteresis, rosakis1999continuum}.

A systematic procedure for extracting the kinetic relation from simulations of a regularized model, measuring the driving force on a transition layer of finite width and validating the result, is therefore missing. Configurational forces offer the natural tool. They are routinely computed in finite element analyses of defects and cracks \cite{steinmann2000application, steinmann2001application}, and path-independent integrals \cite{rice1968path} make them insensitive to the details of the near field. Discrete configurational forces, however, are sensitive to the discretization \cite{mueller2002material}. In phase-field fracture, Hakim and Karma \cite{hakim2009laws} generalized the Eshelby tensor to the regularized model, and derived from it laws of crack motion that they validated against simulations. No comparable procedure exists for moving phase boundaries, in particular for curved fronts, where the measured driving force must account for line tension, and for graded materials, where it must account for the explicit dependence of the energy on position.

This work develops such a procedure and applies it to the model of Joshi et al. \cite{joshi2026instabilities}. Its contributions are as follows. First, we derive from the configurational force balance of the regularized model, expressions for the driving force on flat and circular transition layers that use only the fields in the bulk phases on either side, without extrapolation. These expressions contain the curvature and the gradation of the material exactly, and provide an internal estimate of their own discretization error. Second, we validate the measurement independently. The driving force at the front agrees with that inferred from the macroscopic reaction force through the bulk energy, and the measured front velocity agrees with the kinematic requirement of the imposed loading. Third, we extract the kinetic relation from two specimens chosen to differ in stress state, front geometry and front length, a laterally confined square and a quarter annulus, over three decades of loading rate. Both follow the same threshold-linear relation, and the relation calibrated on either specimen predicts the other at loading rates not used in the calibration. The mobility is set by the viscosity and the structure of the transition layer, and since the time step enters the discrete problem only together with the viscosity, a sweep over loading rates is equivalently a sweep over the viscosity. Fourth, we show that the extracted relation, together with the bulk energy, predicts the macroscopic force--displacement response of the square through a one-dimensional sharp-interface model, with no adjusted parameter. Finally, the same model predicts its own limit: a critical loading rate, given in closed form, beyond which a single front can no longer accommodate the imposed deformation and the transition becomes diffuse. This is analogous to the rate-dependent transition from a few fronts to many observed in shape-memory alloys \cite{iadicola2004rate}.

The remainder of the paper is organized as follows. Section \ref{Sec:Model} summarizes the continuum model, and Section \ref{Sec:Sharp_Interface} the sharp-interface description of phase boundaries, including the one-dimensional bar. Section \ref{Sec:Diffuse_Layer} derives the driving force on a diffuse transition layer. Section \ref{Sec:Experiments} describes the specimens, the discretization and the measurement of kinetic states. Section \ref{Sec:Regimes_Phases} identifies the transition regimes and the phase states, and Section \ref{Sec:Measuring_Force} compares and validates the estimators of the driving force. Section \ref{Sec:Kinetic_Relation} extracts the kinetic relation and tests its predictions across the specimens, and Section \ref{Sec:Macroscopic} uses it to predict the macroscopic response and the limit of single-front propagation. Section \ref{Sec:Conclusion} summarizes the conclusions.

\section{Continuum Model}\label{Sec:Model}

We use the gradient-enhanced nonlocal continuum framework for architected metamaterials of Joshi et al. \cite{joshi2026instabilities}, specialized to isotropy. In this framework, collapse is described as a phase transition between a rarefied and densified phase, driven by the volumetric deformation. This section summarizes the ingredients needed here; their derivation and numerical treatment are given in previous work \cite{joshi2026instabilities}.

\subsection{Kinematics and free energy}\label{Sec:Kinematics_Energy}

Let $\Omega_0\subset\mathbb{R}^2$ be the reference configuration of a body in plane strain, with material points $\mathbf{X}$. The displacement is $\mathbf{u}(\mathbf{X}, t)$, the deformation gradient is $\mathbf{F} = \mathbf{I} + \nabla\mathbf{u}$, with $J = \det\mathbf{F}$ and $\mathbf{C} = \mathbf{F}^{\mathrm{T}}\mathbf{F}$. Since the out-of-plane stretch is unity, $I_1 = \mathrm{tr}\,\mathbf{C} + 1$. In addition to the displacement, the state is described by the nonlocal volume ratio $\tilde{J}(\mathbf{X}, t)$, a scalar field interpreted as a mesoscale average of the local volume ratio $J$ over a region set by the architecture \cite{joshi2026instabilities}. 

The Helmholtz free energy per unit reference volume is
\begin{equation}\label{Eq:Free_Energy}
    \Psi(\mathbf{F},\tilde{J},\nabla\tilde{J};\mathbf{X})
    = \Psi_{\mathrm{C}}\bigl(\mathbf{F};\kappa(\mathbf{X})\bigr)
    + \Psi_{\mathrm{NC}}(\tilde{J})
    + \Psi^{\mathrm{coup}}(J,\tilde{J})
    + \Psi^{\mathrm{grad}}(\nabla\tilde{J}),
\end{equation}
with the poly-convex compressible Neo-Hookean energy
\begin{equation}\label{Eq:PsiC}
    \Psi_{\mathrm{C}} = \frac{\mu}{2}\bigl(I_1-3-2\ln J\bigr) + \frac{\kappa}{2}(\ln J)^2,
\end{equation}
the non-(poly)convex energy of Gao--Ogden type \cite{gao2008multiple}, written in terms of nonlocal volume ratio,
\begin{equation}\label{Eq:PsiNC}
    \Psi_{\mathrm{NC}} = \frac{\alpha}{2}\left[\frac{(1-\tilde{J})^2}{2}-\beta(1-\tilde{J})\right]^2,
\end{equation}
and the local--nonlocal coupling and the gradient regularization,
\begin{equation}\label{Eq:Coup_Grad}
    \Psi^{\mathrm{coup}} = c\,(J-\tilde{J})^2,
    \qquad
    \Psi^{\mathrm{grad}} = d\,\ell^2\,\|\nabla\tilde{J}\|^2.
\end{equation}
Here, $\mu$ and $\kappa$ are shear and bulk moduli; $\alpha$ and $\beta$ control the depth and separation of the energy wells of the two phases; $c$ is the modulus of penalty that ties $\tilde{J}$ to $J$; and $d$ and $\ell$ are the modulus and the nonlocal length scale of the gradient regularization. The length $\ell$ sets the width of the transition layer between the phases. It is treated as a material parameter and held fixed when the mesh is changed, reasoning presented in Remark \ref{Rmk:Length_Scale}. The energy without the gradient contribution, 
\begin{equation}\label{Eq:Bulk_Energy}
    \Psi_{\mathrm{b}} = \Psi_{\mathrm{C}}+\Psi_{\mathrm{NC}}+\Psi^{\mathrm{coup}},
\end{equation}
is the bulk energy of the phases, which enters the driving force on a phase boundary, defined in Section \ref{Sec:Sharp_Interface}. With the local and nonlocal volume ratios being approximately equal $\tilde{J}\approx J$, the rarefied phase has $J \approx 1$, and the densified phase has significantly lower value (for low density materials expected at the order of $J \approx 10^{-1}$).

The parameters listed in Table~\ref{Tab:Parameters} correspond to the nonconvex
energy landscape of \cite{joshi2026instabilities}. The densified phase is reached under loading, and the reverse transition occurs on unloading, so that every loading cycle contains both forward and reverse transition. To fix the site at which the transition nucleates, the bulk modulus is graded linearly with the distance $d_{\mathrm{L}}(\mathbf{X})$ from the loaded boundary,
\begin{equation}\label{Eq:Bulk_Grading}
    \kappa(\mathbf{X}) = \kappa_{\min}
    + (\kappa_{\max}-\kappa_{\min})\,\frac{d_{\mathrm{L}}(\mathbf{X})}{L},
\end{equation}
where $L$ is the extent of the specimen in the direction of propagation. As described in Joshi et al. \cite{joshi2026instabilities}, the softer material next to the loaded boundary is the first to transition. The grading thus acts as an imperfection that selects a single nucleation site, from which one front propagates. The same grading, relating to the loaded boundary, is used in both specimens, described in Section \ref{Sec:Experiments}.

\begin{table}[htbp]
    \centering
    \caption{Material and numerical parameters (dimensionless), identical for both
    specimens.}
    \label{Tab:Parameters}
    \begin{tabular}{lll}
        \hline
        Symbol & Meaning & Value \\
        \hline
        $\mu$ & shear modulus & $1$ \\
        $\kappa_{\max}$ & bulk modulus away from the loaded boundary & $1$ \\
        $\kappa_{\min}$ & bulk modulus at the loaded boundary & $0.9$ \\
        $\alpha$, $\beta$ & Gao--Ogden parameters, Eq.~\ref{Eq:PsiNC} & $150$, $0.5$ \\
        $c$ & local--nonlocal coupling modulus, Eq.~\ref{Eq:Coup_Grad} & $115$ \\
        $d$ & gradient regularization modulus, Eq.~\ref{Eq:Coup_Grad} & $1$ \\
        $\ell$ & nonlocal length scale & $\sqrt{2}/64\approx0.0221$ \\
        $\eta$ & viscosity of phase transition & $5$ \\
        $\delta_{\max}$ & maximum boundary displacement & $0.8$ \\
        $\Delta\delta$ & displacement increment & $1.6\times10^{-3}$ \\
        $h$ & element size along the direction of propagation & $1/32$ \\
        \hline
    \end{tabular}
\end{table}

\subsection{Balance laws and viscosity of phase transition}\label{Sec:Balance_Laws}

The governing equations follow from the principle of virtual power. With the nonlocal volume ratio as an additional kinematic descriptor, the internal power in the reference configuration is
\begin{equation}\label{Eq:Internal_Power}
    \mathcal{P}_{\mathrm{int}} = \int_{\Omega_0}\Bigl(\mathbf{P}:\nabla\dot{\mathbf{u}} + f_{\tilde{J}}\,\dot{\tilde{J}} + \boldsymbol{\xi}_{\tilde{J}}\cdot\nabla\dot{\tilde{J}}\Bigr)\,\mathrm{d}V,
\end{equation}
where $\mathbf{P}$ is the first Piola--Kirchhoff stress, $f_{\tilde{J}}$ is the scalar microforce conjugate to $\tilde{J}$, and $\boldsymbol{\xi}_{\tilde{J}}$ is the microstress conjugate to $\nabla\tilde{J}$. The generalized forces are decomposed into equilibrium and dissipative parts. Dissipation is admitted only in the evolution of $\tilde{J}$, so that $\mathbf{P}$ and $\boldsymbol{\xi}_{\tilde{J}}$ are purely energetic and $f_{\tilde{J}}=f^{\mathrm{eq}}_{\tilde{J}}+f^{\mathrm{visc}}_{\tilde{J}}$. Neglecting inertia and body forces, the external power is $\mathcal{P}_{\mathrm{ext}}=\int_{\partial\Omega_0}\mathbf{T}\cdot\dot{\mathbf{u}}\,\mathrm{d}A$. Requiring $\delta\mathcal{P}_{\mathrm{int}}=\delta\mathcal{P}_{\mathrm{ext}}$ for all admissible variations gives the field equations
\begin{equation}\label{Eq:Equilibrium}
    \nabla\cdot\mathbf{P} = \mathbf{0}, \qquad
    f^{\mathrm{eq}}_{\tilde{J}} - \nabla\cdot\boldsymbol{\xi}_{\tilde{J}} + f^{\mathrm{visc}}_{\tilde{J}} = 0 \qquad\text{in }\Omega_0,
\end{equation}
with $\mathbf{u}=\check{\mathbf{u}}$ or $\mathbf{P}\cdot\mathbf{N}=\check{\mathbf{T}}$ on
complementary parts of $\partial\Omega_0$, and homogeneous microtraction,
$\boldsymbol{\xi}_{\tilde{J}}\cdot\mathbf{N}=0$, on $\partial\Omega_0$.

The Clausius--Duhem inequality is satisfied for all admissible processes by the constitutive relations

\begin{equation}\label{Eq:Constitutive}
    \mathbf{P} = \frac{\partial\Psi}{\partial\mathbf{F}}, \qquad
    f^{\mathrm{eq}}_{\tilde{J}} = \frac{\partial\Psi}{\partial\tilde{J}}, \qquad
    \boldsymbol{\xi}_{\tilde{J}} = \frac{\partial\Psi}{\partial\nabla\tilde{J}}
    = 2d\,\ell^2\,\nabla\tilde{J},
\end{equation}
which leave the dissipation $\mathcal{D}=f^{\mathrm{visc}}_{\tilde{J}}\,\dot{\tilde{J}}\ge0$. Following Gurtin \cite{Gurtin1996}, the viscous microforce derives from the quadratic dissipation potential $\mathcal{R}=\tfrac12\eta\,\dot{\tilde{J}}^2$, with $\eta\ge0$:
\begin{equation}\label{Eq:Dissipation}
    f^{\mathrm{visc}}_{\tilde{J}} = \frac{\partial\mathcal{R}}{\partial\dot{\tilde{J}}} = \eta\,\dot{\tilde{J}}, \qquad
    \mathcal{D} = \eta\,\dot{\tilde{J}}^2 \ge 0 .
\end{equation}
Substituting Eq. \ref{Eq:Constitutive} and \ref{Eq:Dissipation} into the microforce balance, Eq. \ref{Eq:Equilibrium}, gives
\begin{equation}\label{Eq:Microforce}
    \frac{\partial\Psi}{\partial\tilde{J}} - \nabla\cdot\left(\frac{\partial\Psi}{\partial\nabla\tilde{J}}\right) + \eta\,\dot{\tilde{J}} = 0 .
\end{equation}

The viscosity of phase transition contributes to the energetics of the system when $\tilde{J}$ evolves. At nucleation events and during phase propagation the rate of change of $\tilde{J}$ is highest. A moving phase boundary therefore dissipates energy at a rate set by $\eta$ and by the structure of the layer, which makes the response rate dependent. This rate dependence is what a kinetic relation for phase boundary describes. Apart from the nonconvexity of the energy giving rise to hysterisis, $\eta$ is the only other source of dissipation, determining how fast a phase boundary moves under a given driving force. The kinetic relation extracted in this work makes this dependence explicit, in a form that a sharp-interface description can use directly.

\subsection{Time discretization and loading rate}\label{Sec:Loading_Rate}

The rate in the viscous microforce is discretized by the backward Euler method with step $\Delta t$,
\begin{equation}\label{Eq:Backward_Euler}
    \dot{\tilde{J}} \approx \frac{\tilde{J}_{n+1}-\tilde{J}_{n}}{\Delta t},
\end{equation}
and the prescribed boundary displacement $\delta$ is incremented  at every step by a fixed amount $\Delta \delta$ given in Table \ref{Tab:Parameters}. The time $t=n\,\Delta t$ is therefore a pseudo-time, and the loading rate is
\begin{equation}\label{Eq:Loading_Rate}
    \dot{\delta} = \frac{\Delta\delta}{\Delta t}.
\end{equation}
Since the equilibrium part of the response, Eq.~\ref{Eq:Constitutive}, is rate
independent, $\Delta t$ enters the problem only through the viscous term. Varying
$\Delta t$ at fixed $\Delta\delta$ thus varies the loading rate relative to the viscous
relaxation of $\tilde{J}$. More precisely, $\Delta t$ enters the discrete problem only
through the factor $\eta/\Delta t$ of the viscous term, so that two computations with
$(\eta,\Delta t)$ and $(a\eta,a\Delta t)$ solve identical systems at every load step and
differ only in the pseudo-time assigned to each step. The sweep over $\Delta t$ is
therefore equivalently a sweep over the viscosity. The front velocity scales as $1/\eta$
at a given driving force, so that the kinetic relation takes the form
$\eta\,V_N=\hat{\Phi}(f)$. Its mobility is inversely proportional to $\eta$, and its
threshold is independent of $\eta$. In the stable parts of the response, where
$\tilde{J}$ follows $J$ quasi-statically, its rate is small and the viscous term is
negligible, so that the response there does not depend on $\Delta t$, as long as the
loading is slow enough for the viscous term to remain confined to the transition layer;
the limit of this regime is determined in Section~\ref{Sec:Single_Front_Limit}. Within a
moving transition layer, however, $\dot{\tilde{J}}$ is large, and the viscous microforce
sets the velocity at which the layer propagates for a given driving force. Each choice of
$\Delta t$ therefore produces phase boundaries moving at a different speed. A sweep over
$\Delta t$ spanning several decades samples the kinetic relation over a corresponding
range of velocities. All quantities are dimensionless, and velocities are measured in
units of reference length per unit pseudo-time.

\section{Phase Boundaries as Sharp Interfaces}\label{Sec:Sharp_Interface}

On scales large compared with the nonlocal length $\ell$, the transition layer between the rarefied and densified phases appears as a surface across which the deformation jumps. This section recalls the sharp-interface description of such a surface: the driving force that acts on it, and the kinetic relation that determines its motion \cite{abeyaratne1990driving, abeyaratne2006evolution}. It then specializes this description to a one-dimensional bar, which is used in Section \ref{Sec:Macroscopic} to predict the macroscopic response.

\subsection{Driving force and kinetic relation}\label{Sec:Driving_Force_Kinetics}

Consider a sharp phase boundary $\mathcal{S}$ in the reference configuration, with a unit
normal $\mathbf{N}$ that points into the rarefied phase, i.e.\ in the direction in which
the boundary moves during the forward transition. This orientation is kept fixed, so that
the normal velocity $V_N$ is positive for the forward transition and negative for the
reverse transition. For a field $q$, let $q^{+}$ and $q^{-}$ denote its limits on the
rarefied and densified sides of $\mathcal{S}$, and define the jump and the average
\begin{equation}\label{Eq:Jump_Average}
    [\![q]\!] = q^{+}-q^{-},
    \qquad
    \langle q\rangle = \tfrac{1}{2}\left(q^{+}+q^{-}\right).
\end{equation}
The displacement is continuous across $\mathcal{S}$, so that the deformation gradient can jump only in its normal component, as expressed by the Hadamard condition
\begin{equation}\label{Eq:Hadamard}
    [\![\mathbf{F}]\!] = \mathbf{a}\otimes\mathbf{N}
\end{equation}
for some vector $\mathbf{a}$. Since inertia is neglected in the balance of Eq. \ref{Eq:Equilibrium}, equilibrium requires the traction to be continuous across the boundary, whether it is at rest or moving,
\begin{equation}\label{Eq:Traction_Continuity}
    [\![\mathbf{P}]\!]\,\mathbf{N} = \mathbf{0}.
\end{equation}
The motion of the boundary dissipates energy at the rate $f\,V_N$ per unit reference area, where the driving force \cite{truskinovsky1982equilibrium, abeyaratne1990driving}
\begin{equation}\label{Eq:Driving_Force_Sharp}
    f = [\![\Psi_{\mathrm{b}}]\!] - \langle\mathbf{P}\rangle:[\![\mathbf{F}]\!]
\end{equation}
is the energy released per unit reference area swept by the boundary, with $\Psi_{\mathrm{b}}$ the bulk energy of Eq. \ref{Eq:Bulk_Energy}. Combined with the Hadamard condition and the continuity of the traction, the product $\langle\mathbf{P}\rangle:[\![\mathbf{F}]\!]$ reduces to $(\mathbf{P}\mathbf{N})\cdot\mathbf{a}$, in which the traction is single valued. The driving force is then the jump of the normal component of the Eshelby stress \cite{Eshelby1975,Gurtin2000},

\begin{equation}\label{Eq:Eshelby_Sharp}
    f = [\![\mathbf{N}\cdot\boldsymbol{\Sigma}\mathbf{N}]\!],
    \qquad
    \boldsymbol{\Sigma} = \Psi_{\mathrm{b}}\,\mathbf{I}-\mathbf{F}^{\mathrm{T}}\mathbf{P}.
\end{equation}

Eshelby introduced $\boldsymbol{\Sigma}$ as the energy-momentum tensor of elasticity \cite{Eshelby1975}. In the absence of inertia, which is the setting of this work, the energy-momentum tensor reduces to the Eshelby stress of Eq. \ref{Eq:Eshelby_Sharp}; with inertia, it contains the kinetic energy as well, and the jump conditions across a moving boundary acquire momentum terms. Only the normal components of $\mathbf{F}$ and $\mathbf{P}$ enter Eq. \ref{Eq:Eshelby_Sharp}, since the tangential components of $\mathbf{F}$ are continuous by the Hadamard condition. This form is the starting point for measuring the driving force across a transition layer of finite width in Section \ref{Sec:Diffuse_Layer}.

The second law of thermodynamics requires the dissipation to be non-negative,
\begin{equation}\label{Eq:Second_Law_Interface}
    f\,V_N \ge 0,
\end{equation}
so that the boundary can move in the direction of $\mathbf{N}$, transforming rarefied
into densified material, only if $f>0$, and against it only if $f<0$. Equilibrium, compatibility, and the continuity of traction do not determine $V_N$. The missing information is a constitutive statement for the moving boundary, the kinetic relation \cite{abeyaratne1991kinetic, abeyaratne2006evolution}
\begin{equation}\label{Eq:Kinetic_Relation}
    V_N = \Phi(f), \qquad
    f\,\Phi(f)\ge0,
\end{equation}
which is the object of this work. In a sharp-interface theory, $\Phi$ is a material input. In the regularized model of Section \ref{Sec:Model}, it is implicit, and it emerges from nonconvex component of the energy density and the viscous dissipation in the transition layer.

\subsection{One-dimensional bar}\label{Sec:Bar_Theory}

\begin{figure}[htbp]
    \centering
    \includegraphics[width=\textwidth]{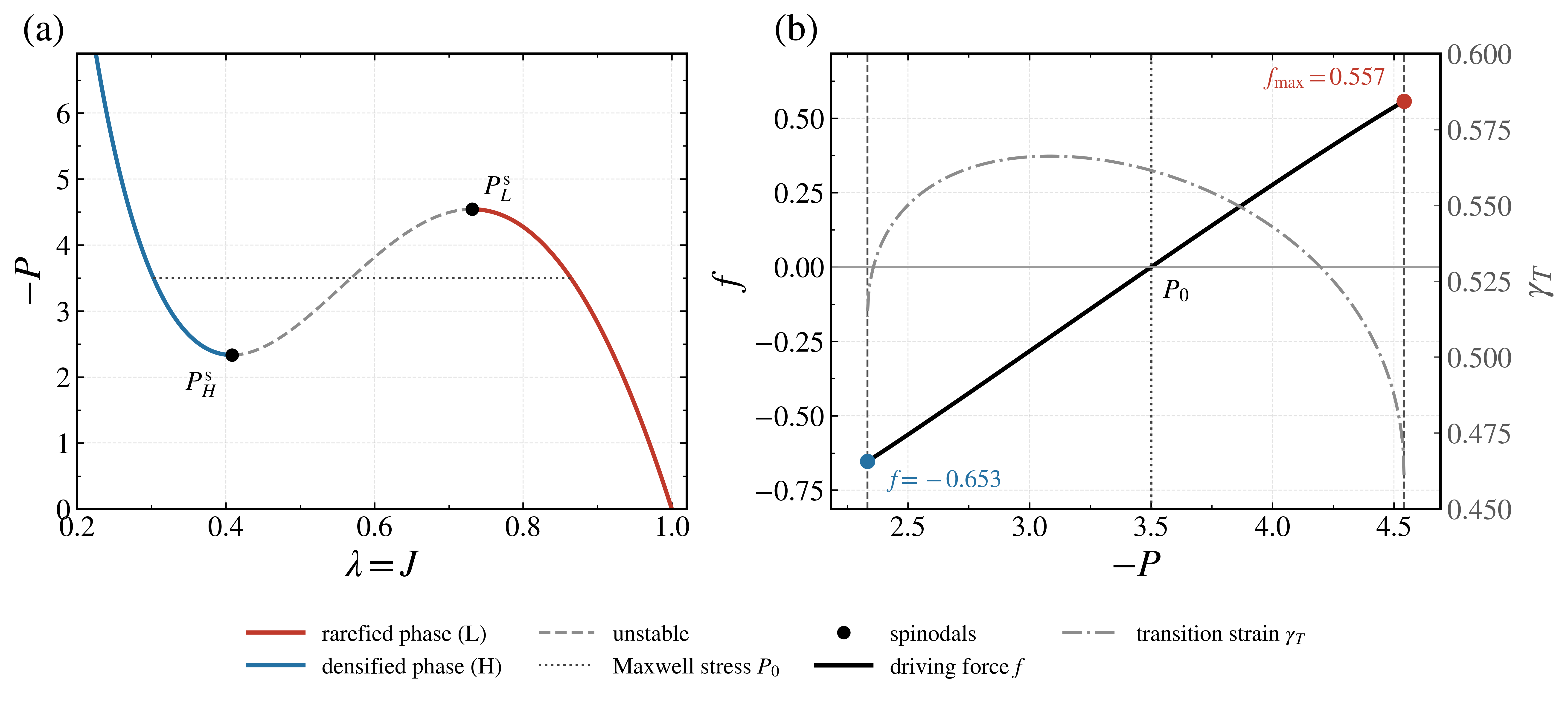}
    \caption{Bulk response of the laterally confined bar, from Eq. \ref{Eq:Psi_1D}
    with the parameters of Table \ref{Tab:Parameters} and $\kappa=0.95$.
    (a)~Compressive stress against stretch: the rarefied (L) and densified (H)
    branches, the unstable branch between the spinodals $P_L^{\mathrm{s}}$ and
    $P_H^{\mathrm{s}}$, and the Maxwell stress $P_0$. (b)~Driving force $f(P)$ of
    Eq. \ref{Eq:Driving_Force_1D} between the spinodals, vanishing at $P_0$; its values
    at the spinodals bound the driving force that a single front can sustain on
    loading and on unloading. The transition strain $\gamma_T$ (right axis) decreases
    toward both spinodals. Compressive stresses are negative; the reaction force of
    the specimen is $\bar{F}=-P$.}
    \label{Fig:Bar_Response}
\end{figure}

The square specimen of Section \ref{Sec:Experiments} is laterally confined and compressed along its height, which makes its deformation uniaxial, $\mathbf{F} = \mathrm{diag}(1,\lambda)$, with $J = \lambda$ and $I_1 = \lambda^2+2$. It is therefore a one-dimensional bar of unit height, along which the stress $P=P_{22}$ is uniform. Within each phase, $\nabla\tilde{J}$ vanishes and the nonlocal volume ratio takes the value that minimizes the bulk energy at the given stretch. The bulk energy of Eq. \ref{Eq:Bulk_Energy} then reduces to a function of the stretch alone,
\begin{equation}\label{Eq:Psi_1D}
    \Psi_{\mathrm{b}}(\lambda;\kappa) = \frac{\mu}{2}\left(\lambda^2-1-2\ln\lambda\right)
    + \frac{\kappa}{2}(\ln\lambda)^2 + \min_{\tilde{J}}\Bigl[\Psi_{\mathrm{NC}}(\tilde{J})+c\,(\lambda-\tilde{J})^2\Bigr].
\end{equation}
For the parameters of Table~\ref{Tab:Parameters}, the function minimized in
Eq.~\ref{Eq:Psi_1D} is strictly convex in $\tilde{J}$: the coupling contributes $2c=230$
to its second derivative, whereas $\Psi_{\mathrm{NC}}''\ge-18.75$. The minimizer is
therefore unique for every stretch, and $\Psi_{\mathrm{b}}(\lambda;\kappa)$ is a
single-valued, smooth function. Its non-convexity in $\lambda$ gives rise to the two
phases: for a given stress $P$, the rarefied and densified phases are the local minima of
the Gibbs energy $\Psi_{\mathrm{b}}-P\lambda$, i.e.\ the stationary points with
$\partial^2\Psi_{\mathrm{b}}/\partial\lambda^2>0$. Its stress $P = \partial \Psi_{\mathrm{b}}/\partial\lambda$ is non-monotonic, as Fig. \ref{Fig:Bar_Response}(a) shows for $\kappa=0.95$, the value at the middle of the measurement window. For a compressive stress between the two spinodals, $P_L^{\mathrm{s}}<P<P_H^{\mathrm{s}}$, the rarefied and densified phases coexist on the two stable branches, with stretches $\lambda_L(P;\kappa)$ and $\lambda_H(P;\kappa)$. At the spinodal $P_L^{\mathrm{s}}=-4.54$ the rarefied phase loses stability, and at $P_H^{\mathrm{s}}=-2.33$ the densified phase does.


Because inertia is neglected, the traction is continuous across the front by Eq. \ref{Eq:Traction_Continuity} at every loading rate, and not only in the limit of slow loading. Both phases are therefore at the same stress $P$, and for uniform phases the driving force of Eq. \ref{Eq:Driving_Force_Sharp} becomes the difference of their Gibbs energies,
\begin{equation}\label{Eq:Driving_Force_1D}
    f(P;\kappa) = G_L - G_H, \qquad
    G = \Psi_{\mathrm{b}}-P\lambda,
\end{equation}
with $\mathbf{N}$ pointing into the rarefied phase. With inertia, the traction would jump across a moving boundary, $[\![\mathbf{P}]\!]\mathbf{N}=-\rho_0V_N[\![\mathbf{v}]\!]$, with $\rho_0$ the reference density and $\mathbf{v}$ the material velocity. Eq. \ref{Eq:Driving_Force_Sharp} would remain valid \cite{abeyaratne1990driving}, but not its reduction to a difference of Gibbs energies at a common stress. The processes considered here are thus dissipative and rate dependent, through the viscosity of Eq. \ref{Eq:Dissipation}, but quasistatic in the sense that they are free of inertia. Since $\partial G/\partial P = -\lambda$ the driving force changes with stress at the rate

\begin{equation}\label{Eq:dfdP}
    \frac{\partial f}{\partial P} = -\gamma_T, \qquad
    \gamma_T(P;\kappa) = \lambda_L-\lambda_H,
\end{equation}
where $\gamma_T$ is the transition strain. The driving force vanishes at the Maxwell stress, $P_0=-3.50$, and grows as the stress becomes more compressive. The transition strain, $\gamma_T = 0.561$ at the Maxwell stress, decreases toward both spinodals, as Fig. \ref{Fig:Bar_Response}(b) shows, because the two branches approach each other where one of them loses stability. The driving force is bounded by its values at the spinodal. On loading, the rarefied phase ahead of the front can sustain at most
\begin{equation}\label{Eq:Spinodal_Bound}
    f \le f_{\max} = f\bigl(P_L^{\mathrm{s}};\kappa\bigr),
\end{equation}
with $f_{\max} = 0.557$ at $\kappa=0.95$. On unloading, the densified phase can sustain at most $|f| = |f(P_H^{\mathrm{s}};\kappa)|=0.653$. These bounds limit how fast a single front can move, a limit that becomes central in Section \ref{Sec:Single_Front_Limit}.

In a two-phase state, the densified phase occupies $y_f\le y\le1$, next to the loaded edge, and the front at $y=y_f$ moves downward, so that $V_N=-\dot{y}_f$. Because the bulk modulus is graded, the stretch of each phase depends on position through $\kappa(y)$. The prescribed displacement $\delta(t)$ and the kinetic relation then determine the stress and the position of the front through
\begin{equation}\label{Eq:Bar_1D}
    1-\delta = \int_0^{y_f}\lambda_L\bigl(P;\kappa(y)\bigr)\,\mathrm{d}y + \int_{y_f}^{1}\lambda_H\bigl(P;\kappa(y)\bigr)\,\mathrm{d}y, \qquad
    \dot{y}_f = -\Phi\Bigl(f\bigl(P;\kappa(y_f)\bigr)\Bigr),
\end{equation}
while the homogeneous states satisfy the length condition alone. A phase nucleates where its parent phase first reaches its spinodal. On loading, this is the soft edge next to the loaded boundary, where $P_L^{\mathrm{s}}$ is least compressive. On unloading, it is the stiff opposite edge, where $P_H^{\mathrm{s}}$ is the most compressive. The bulk energy and the kinetic relation thus determine the complete force--displacement response, without any further parameters.

While a single front propagates at a steady stress, differentiating the length condition of Eq. \ref{Eq:Bar_1D} in time shows that the imposed displacement is taken up entirely by the motion of the front, $\dot{\delta} = \gamma_T V_N$. The front velocity is therefore set by the loading rate, and the kinetic relation fixes the stress at which the front moves. The plateau stress follows from
\begin{equation}\label{Eq:Plateau_Condition}
    \Phi\bigl(f(P)\bigr) = \frac{\dot{\delta}}{\gamma_T(P)}.
\end{equation}
A solution exists only if the driving force required by the kinetic relation does not exceed the spinodal bound of Eq. \ref{Eq:Spinodal_Bound}. This condition determines the fastest loading rate that a single front can accommodate.

\section{Driving Force on a diffuse transition layer}\label{Sec:Diffuse_Layer}

In the regularized model, the phase boundary is a transition layer whose width is set by $\ell$. Inside the layer the fields vary continuously, so the one-sided limits that enter the sharp-interface driving force of Eq. \ref{Eq:Driving_Force_Sharp} are not defined there. They are approached only in the bulk phases on either side. This section derives, from the balance of configurational forces of the nonlocal model, expressions for the driving force that use the fields in the bulk phases alone, without evaluating or extrapolating them at the front.

\subsection{Configurational force balance}\label{Sec:Config_Balance}

For the free energy of Eq. \ref{Eq:Free_Energy}, the Eshelby stress includes a contribution from the gradient of the nonlocal volume ratio \cite{Gurtin2000},
\begin{equation}\label{Eq:Eshelby_Gradient}
    \boldsymbol{\Sigma} = \Psi\,\mathbf{I}-\mathbf{F}^{\mathrm{T}}\mathbf{P} -\nabla\tilde{J}\otimes\boldsymbol{\xi}_{\tilde{J}} = \Psi\,\mathbf{I}-\mathbf{F}^{\mathrm{T}}\mathbf{P} - 2d\,\ell^2\,\nabla\tilde{J}\otimes\nabla\tilde{J}.
\end{equation}
In the bulk phases $\nabla\tilde{J}$ vanishes, $\Psi$ reduces to $\Psi_{\mathrm{b}}$, and $\boldsymbol{\Sigma}$ reduces to the Eshelby stress of the sharp-interface description in Eq. \ref{Eq:Eshelby_Sharp}. Using the balance laws of Section \ref{Sec:Balance_Laws}, a direct computation, given in Appendix \ref{App:Config_Balance}, yields the configurational force balance
\begin{equation}\label{Eq:Config_Balance}
    \nabla\cdot\boldsymbol{\Sigma} = \left.\frac{\partial\Psi}{\partial\mathbf{X}}\right|_{\mathrm{expl}} - \eta\,\dot{\tilde{J}}\,\nabla\tilde{J}.
\end{equation}
The first term on the right is the explicit dependence of the energy on position, which here arises only from the graded bulk modulus of Eq. \ref{Eq:Bulk_Grading},
\begin{equation}\label{Eq:Inhomogeneity_Force}
    \left.\frac{\partial\Psi}{\partial\mathbf{X}}\right|_{\mathrm{expl}} = \frac{\partial\Psi}{\partial\kappa}\,\nabla\kappa = \frac{1}{2}(\ln J)^2\,\nabla\kappa.
\end{equation}
The second term is the configurational force exerted by the viscous dissipation, which is non-zero only where $\tilde{J}$ evolves, i.e. in a moving transition layer. A moving layer is thus driven by the change of $\boldsymbol{\Sigma}$ across it and resisted by viscous dissipation. Integrating Eq. \ref{Eq:Config_Balance} across the layer, between points in the two bulk phases, turns this statement into a measurement of driving force. The integration is carried out for a flat front in Section \ref{Sec:Flat_Estimator} and for a circular front in Section \ref{Sec:Circular_Estimator}.

\subsection{Flat front}\label{Sec:Flat_Estimator}

Consider a flat front that moves steadily along its normal $\mathbf{N}$ with speed $V_N$, with fields that are uniform along the front. The nonlocal volume ratio then depends only on the coordinate $\zeta=\mathbf{N}\cdot\mathbf{X}-\int V_N\,\mathrm{d}t$ that moves with the front, so that $\dot{\tilde{J}}=-V_N\,\tilde{J}'$ with $\tilde{J}'=\mathrm{d}\tilde{J}/\mathrm{d}\zeta$. Projecting Eq. \ref{Eq:Config_Balance} onto $\mathbf{N}$ and integrating from a point $A$ in the bulk phase behind the front to a point $B$ in the bulk phase ahead of it gives
\begin{equation}\label{Eq:Flat_Balance}
    f = \Sigma_{NN}(B)-\Sigma_{NN}(A) -\int_A^B \frac{1}{2}(\ln J)^2\,\frac{\partial\kappa}{\partial\zeta}\,\mathrm{d}\zeta = \eta\,V_N\int_A^B \tilde{J}'^{\,2}\,\mathrm{d}\zeta,
\end{equation}
with $\Sigma_{NN}=\mathbf{N}\cdot\boldsymbol{\Sigma}\mathbf{N}$. At $A$ and $B$, the normal components of $\boldsymbol{\Sigma}$ take its bulk values, so that first two terms are the sharp-interface driving force of Eq. \ref{Eq:Eshelby_Sharp}. The integral corrects it for the change of bulk modulus between $A$ and $B$. For gradation of Table \ref{Tab:Parameters}, this correction amounts to $0.005$--$0.009$, comparable to the differences between specimens examined in Section \ref{Sec:Kinetic_Relation}. Since the right-hand side vanishes outside the layer, the result does not depend on where $A$ and $B$ are placed within the bulk phases.

The right-hand side of Eq. \ref{Eq:Flat_Balance} is the dissipation per unit area swept, divided by $V_N$. The balance therefore has the form of a linear kinetic relation, 
\begin{equation}\label{Eq:Mobility_Estimate}
    V_N = M f, \qquad
    M = \left(\eta\int\tilde{J}'^{\,2}\,\mathrm{d}\zeta\right)^{-1} \approx \frac{1}{\eta\,\frac{2G}{3}\,|[\![\tilde{J}]\!]|},
\end{equation}
with a mobility set by the viscosity and the structure of the transition layer. The approximation holds for a layer of $\tanh$ profile with maximum gradient $G$ and jump $[\![\tilde{J}]\!]$, which in the bulk phases equals the transition strain $\gamma_T$ of Eq. \ref{Eq:dfdP}. A sharper layer, or a larger jump across it, dissipates more per unit advance, and the boundary moves more slowly under the same driving force. The mobility is constant only as long as the layer keeps its structure. How this structure changes at fast loading rates, what that implies for the kinetic relation, is examined in Section \ref{Sec:Common_Relation}. The continuum argument leading to Eq. \ref{Eq:Mobility_Estimate} contains no threshold. A threshold in the measured kinetic relation must therefore arise from effects not contained in this argument.

\subsection{Circular front}\label{Sec:Circular_Estimator}

For a radially symmetric front, described in polar coordinates $(R, \Theta)$ about its center of curvature, $\tilde{J} = \tilde{J}(R,t)$ and the shear components of $\boldsymbol{\Sigma}$ vanish. The radial component of Eq. \ref{Eq:Config_Balance} reads
\begin{equation}\label{Eq:Polar_Balance}
    \frac{\partial\Sigma_{RR}}{\partial R} + \frac{\Sigma_{RR}-\Sigma_{\Theta\Theta}}{R} = \frac{1}{2}(\ln J)^2\,\frac{\mathrm{d}\kappa}{\mathrm{d}R} - \eta\,\dot{\tilde{J}}\,\tilde{J}_{,R}.
\end{equation}
For a front that moves outward with speed $V_N$, $\dot{\tilde{J}}=-V_N\,\tilde{J}_{,R}$. Integrating Eq. \ref{Eq:Polar_Balance} from a ring $R=A$ in the bulk phase behind the front to a ring $R=B$ in the bulk phase ahead of it gives the driving force
\begin{equation}\label{Eq:Driving_Force_Exact}
    f = \Sigma_{RR}(B)-\Sigma_{RR}(A) -\int_A^B\frac{\Sigma_{\Theta\Theta}-\Sigma_{RR}}{R}\,\mathrm{d}R -\int_A^B\frac{1}{2}(\ln J)^2\,\frac{\mathrm{d}\kappa}{\mathrm{d}R}\,\mathrm{d}R = \eta\,V_N\int_A^B\tilde{J}_{,R}^{\,2}\,\mathrm{d}R,
\end{equation}
where, from Eq. \ref{Eq:Eshelby_Gradient},
\begin{equation}\label{Eq:Sigma_Components}
\begin{aligned}
    \Sigma_{RR} &= \Psi-(\mathbf{F}^{\mathrm{T}}\mathbf{P})_{RR} - 2d\,\ell^2\,\tilde{J}_{,R}^{\,2},\\
    \Sigma_{\Theta\Theta}-\Sigma_{RR} &= (\mathbf{F}^{\mathrm{T}}\mathbf{P})_{RR}-(\mathbf{F}^{\mathrm{T}}\mathbf{P})_{\Theta\Theta} + 2d\,\ell^2\left(\tilde{J}_{,R}^{\,2} -R^{-2}\tilde{J}_{,\Theta}^{\,2}\right).
\end{aligned}
\end{equation}
Compared with the flat front, Eq. \ref{Eq:Driving_Force_Exact} contains the hoop term $(\Sigma_{\Theta\Theta}-\Sigma_{RR})/R$. Part of it accounts for the radial variation of the fields in the bulk phases on either side of the front. The remainder is concentrated in the transition layer, where the gradient of $\tilde{J}$ contributes to the hoop stress. This excess is the line tension of the front: with $\Gamma=\int(\Sigma_{\Theta\Theta}-\Sigma_{RR})_{\mathrm{ex}}\,\mathrm{d}R$, it contributes $\Gamma/R_f$, the energy required to lengthen a circular front of radius $R_f$. Both parts are contained in Eq. \ref{Eq:Driving_Force_Exact} exactly, without the choice of a dividing surface. As for the flat front, the driving force is obtained from the fields on the two rings in the bulk phases and from integrals between them. The radial balance of Eq. \ref{Eq:Polar_Balance} makes the result independent of where the rings are placed, which provides an internal consistency check on the measurement. In the limit of an infinite radius the hoop term vanishes, and Eq. \ref{Eq:Driving_Force_Exact} reduces to Eq. \ref{Eq:Flat_Balance}.

\begin{rmk}\label{Rmk:Extrapolation}
An alternative estimator evaluates Eq. \ref{Eq:Driving_Force_Sharp} directly. The one-sided limits $\Psi_{\mathrm{b}}^{\pm}$ and $F_{RR}^{\pm}$ are obtained by extrapolating the bulk fields to the front, the traction is read at the front, and the line tension is added as a separate correction $\Gamma/R_f$. This requires a model for the radial variation of the bulk fields. The form $a+b/R^2$, which is exact for the small-strain solution of a pressurized annulus, is inaccurate in the densified phase, where $F_{RR}\approx0.25$. Since $f$ is a small difference of two terms of order unity, $[\![\Psi_{\mathrm{b}}]\!]\approx2$ and $\langle\mathbf{P}\rangle:[\![\mathbf{F}]\!]\approx2.2$, an extrapolation error of one percent produces an error of about $0.02$ in $f$. Section \ref{Sec:Estimators_Annulus} shows that this introduces a spurious offset between the specimens, which Eq. \ref{Eq:Driving_Force_Exact} removes.
\end{rmk}

\section{Numerical Experiments}\label{Sec:Experiments}

A kinetic relation that characterizes the material must not depend on the boundary-value problem from which it is extracted. We therefore extract it from two specimens chosen to differ in every respect that a boundary-value problem imposes on a moving phase boundary: the stress state, the geometry of the front and its length. The material, the discretization of the transition layer and the measurement procedure are the same in both.

\subsection{Specimens and loading}\label{Sec:Specimens}

The first specimen is a unit square, $\Omega_0=(0,1)^2$, compressed by prescribing the vertical displacement $u_2=-\delta$ on its top edge, with $u_2=0$ on the bottom edge and
$u_1=0$ on the lateral edges, as in the confined compression tests of Joshi et al. \cite{joshi2026instabilities}. The lateral constraint makes the deformation uniaxial, so that the square is the one-dimensional bar of Section~\ref{Sec:Bar_Theory}. The bulk modulus is lowest at the loaded top edge, where the transition nucleates. A flat front of constant length then propagates downward.

\begin{figure}[h!]
    \centering
    \includegraphics[width=0.85\textwidth]{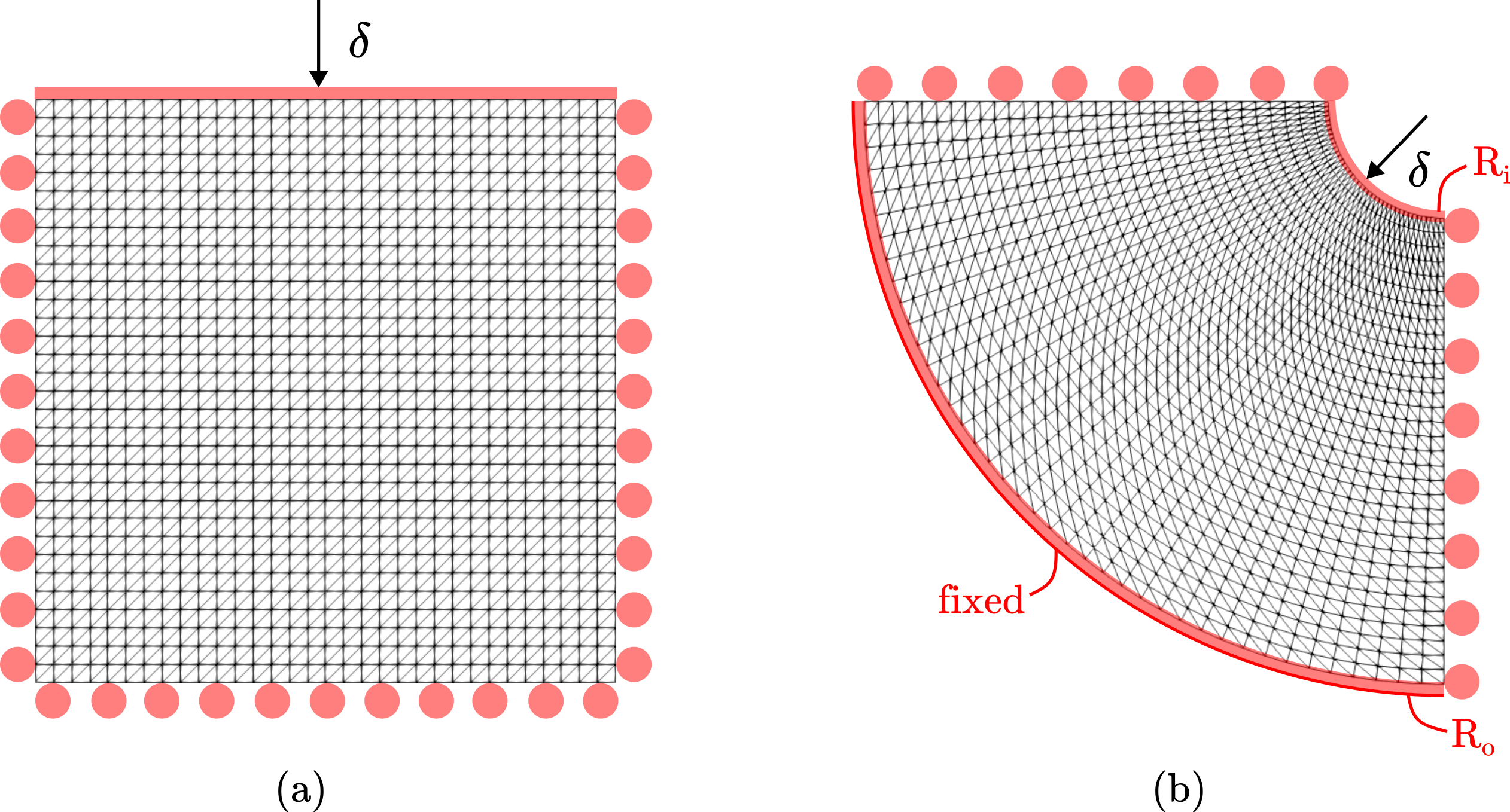}
    \caption{Specimens, boundary conditions and direction of front propagation, shown on
    the reference configuration with the finite element meshes.
    (a)~Unit square, $0\le x,y\le1$, under uniaxial compression: the vertical
    displacement $u_2=-\delta$ is prescribed on the top edge, while rollers on the bottom
    edge ($u_2=0$) and on the lateral edges ($u_1=0$) confine the specimen. A flat front
    nucleates at the loaded top edge and propagates downward. (b)~Quarter annulus with
    inner radius $R_i=0.25$ and outer radius $R_o=1.25$, $\pi\le\Theta\le3\pi/2$: the
    radial displacement $\mathbf{u}=\delta\,\mathbf{E}_R$ is prescribed on the inner
    surface, the outer surface is fixed, and symmetry conditions apply on the two
    straight edges. A circular front nucleates at the inner surface and propagates
    outward. In both specimens, $\delta$ is increased from $0$ to $\delta_{\max}=0.8$ and
    returned to $0$, and the bulk modulus is graded linearly from $\kappa_{\min}$ at the
    loaded boundary to $\kappa_{\max}$ at the opposite boundary.}
    \label{Fig:Geometries}
\end{figure}

The second specimen is a quarter annulus, $R_i\le R\le R_o$ and $\pi\le\Theta\le3\pi/2$, with $R_i=0.25$ and $R_o=1.25$. It is loaded by the radial displacement $\mathbf{u}=\delta\,\mathbf{E}_R$ of its inner surface, where $\mathbf{E}_R$ is the radial unit vector of the reference configuration. The outer surface is fixed, and symmetry conditions are applied on the two straight edges. The deformation is radially symmetric. Unlike in the square, the hoop stretch $F_{\Theta\Theta}=1+u_R/R$ differs from unity, and the volume ratio $J=F_{RR}F_{\Theta\Theta}$ involves both stretches. The bulk modulus is lowest at the loaded inner surface. The transition nucleates there, and a circular front propagates outward, doubling its length, $\pi R_f/2$, across the measurement window. The two specimens and their boundary conditions are shown in Fig.~\ref{Fig:Geometries}.

In both specimens, the boundary displacement is increased from zero to $\delta_{\max}=0.8$ in $500$ equal increments and returned to zero in another $499$. Every loading cycle thus contains a forward transition on loading and a reverse transition on unloading. The cycle is repeated for pseudo-time steps between $\Delta t=0.05$ and $100$, which by Eq.~\ref{Eq:Loading_Rate} varies the loading rate over more than three decades. The runs serve three purposes. Those at $\Delta t=0.15$, $0.25$, $0.5$, $1$, $5$, $10$ and $100$ calibrate the kinetic relation. Those at $\Delta t=0.35$, $1.5$, $2$ and $3$ are withheld from the calibration and used to test its predictions in Section~\ref{Sec:Cross_Prediction}. The fastest runs, at $\Delta t=0.05$ and $0.1$, probe the limits of the description in Section~\ref{Sec:Regimes}. The same protocol and the same values of $\Delta t$ are used
for both specimens.

\subsection{Discretization}\label{Sec:Discretization}

The coupled problem for $(\mathbf{u},\tilde{J})$ is solved with the mixed finite
element formulation of Joshi et al. \cite{joshi2026instabilities}, implemented in \texttt{FEniCS} \cite{logg2012automated,FEniCSAlnaes2015}. The displacement is interpolated with quadratic and the nonlocal volume ratio with linear Lagrange elements. The square is discretized by a structured $32\times32$ mesh of triangles with uniformly oriented diagonals. The annulus is discretized by a mesh with $32$ divisions in $R$ and $40$ in $\Theta$, constructed in the $(R,\Theta)$ plane and mapped to the physical domain, with the same diagonal pattern. Both meshes therefore have the element size $h=1/32$ along the direction of propagation and the same element topology, and the cells of the annulus at mid-radius have nearly the same dimensions as those of the square. Since the circular front is aligned with rings of elements, as the flat front is aligned with rows, the transition layer is represented in the same way in both specimens. The convergence of the formulation under mesh refinement is demonstrated in Joshi et al. \cite{joshi2026instabilities}.

\begin{rmk}\label{Rmk:Length_Scale}
In Joshi et al. \cite{joshi2026instabilities}, the nonlocal length was defined from the average element size of the mesh in use. When two specimens are discretized by different
meshes, such a definition makes $\ell$ differ between them, and with it the width of the transition layer, the energy stored in it and, through Eq.~\ref{Eq:Mobility_Estimate}, the mobility of the phase boundary. A comparison of the kinetic relations of the two specimens would then compare two different materials. Here, $\ell$ is therefore treated as a material parameter and set to $\ell=\sqrt{2}/64$, the mean element circumradius of the $32\times32$ mesh of the square, for both specimens. For the same reason, both meshes have the same element size along the direction of propagation and the same element topology. The transition layer spans only a few elements, so a different diagonal pattern would change how the layer is represented, and with it the measured driving force, even at fixed $h$ and $\ell$.
\end{rmk}

At every load step, the coupled nonlinear system is solved monolithically by Newton's
method with a line search, using a direct solver for the linearized systems and absolute and relative tolerances of $10^{-9}$. When the monolithic solve does not converge, the step is completed by the staggered scheme. This scheme updates the displacement and the nonlocal volume ratio in turn until the change of $\tilde{J}$ falls below $10^{-3}$ in the maximum norm, and passes the result back to the monolithic solver.

\subsection{Measuring kinetic states}\label{Sec:Measurement}

At every load step, the position of the front, its velocity and the driving force are measured. The procedure is the same in both specimens once the Cartesian coordinates of the square are mapped onto the polar coordinates of the annulus, as summarized in Table \ref{Tab:Correspondence}. In both, the front moves along a single coordinate of reference configuration, $y$ in the square and $R$ in the annulus. The forward direction is the direction of motion on loading, away from the loaded boundary. It is described by a sign $s$, equal to $-1$ in the square and $+1$ in the annulus. The driving force, the velocity and the dissipation $f\,V_N$ are all defined per unit reference length of the front. The growth of the circular front therefore does not enter the kinetic data, and its one physical consequence, the line tension, is contained in Eq. \ref{Eq:Driving_Force_Exact}. All measurements are restricted to a window covering the middle half of the propagation coordinate. This excludes the nucleation of the front and its interaction with the opposite boundary.

\begin{table}[htbp]
    \centering
    \caption{Correspondence of the measured quantities between the two specimens, all
    evaluated in the reference configuration.}
    \label{Tab:Correspondence}
    \small
    \begin{tabular}{lll}
        \hline
        & Square & Quarter annulus \\
        \hline
        Propagation coordinate & $y$ & $R$ \\
        Coordinate along the front & $x\in(0,1)$ & arc length $R\Theta$ \\
        Loaded boundary & top edge, $y=1$ & inner surface, $R=R_i$ \\
        Forward direction & $s=-1$ (downward) & $s=+1$ (outward) \\
        Length of the front & $1$ & $\pi R_f/2$ \\
        Normal components of $\mathbf{F}$, $\mathbf{P}$ & $F_{22}$, $P_{22}$ & $F_{RR}$, $P_{RR}$ \\
        Continuous tangential stretch & $F_{11}=1$ & $F_{\Theta\Theta}=1+u_R/R$ \\
        Front velocity & $V_N=s\,\dot{y}_f$ & $V_N=s\,\dot{R}_f$ \\
        Driving force & Eq.~\ref{Eq:Flat_Balance}, line pairs & Eq.~\ref{Eq:Driving_Force_Exact}, ring pairs \\
        Measurement window & $y_f\in[0.25,\,0.75]$ & $R_f\in[0.5,\,1.0]$ \\
        \hline
    \end{tabular}
\end{table}

\paragraph{Front position and velocity}
The front is located without a threshold on $\tilde{J}$, as the position of the largest
gradient of $\tilde{J}$ averaged along the front, i.e. over $x$ in the square and over
$\Theta$ in the annulus. The magnitude $G$ of this gradient is recorded as a measure of how sharply the transition is localized. Since the displacement increment is fixed, the front advances by only about a tenth of an element per load step, at every loading rate. Its position, which the mesh resolves to a fraction of an element, therefore changes in small discrete increments rather than continuously from step to step. The velocity is obtained as the slope of a straight line fitted by least squares to the front positions over $11$ consecutive steps centered on the current one, i.e.\ over about one element of travel, multiplied by $s$. This is short compared with the $150$--$220$ steps the front takes to cross the measurement window. In the square, the velocity measured in this way can be checked against the kinematic requirement $V_N=\dot{\delta}/\gamma_T$ of Section \ref{Sec:Bar_Theory}, with $\gamma_T$ evaluated from the bulk energy at the measured plateau stress. The two agree to within $4\%$ for $\Delta t\le1$ on both branches and on unloading at all rates, and to within $14\%$ on loading at the slowest rates.

\paragraph{Driving force}
The driving force is evaluated with the configurational-balance expressions of Section \ref{Sec:Diffuse_Layer}: Eq. \ref{Eq:Flat_Balance} in the square and Eq.\ref{Eq:Driving_Force_Exact} in the annulus. The fields entering them are averaged along lines of constant $y$ in the square and along rings of constant $R$ in the annulus, on $121$ positions spanning five element sizes on either side of the front. The driving force is computed for every symmetric pair of positions between $2h$ and $5h$ from the front, which lie in the bulk phases, and the mean over the pairs is retained. Since the balance makes the result independent of the pair, the spread over the pairs measures the discretization error. Its median is below $10^{-3}$ in the square, whose phases are uniform, and between $0.013$ and $0.016$ in the annulus. Both are below the step-to-step scatter of the driving force, which is dominated by the discrete motion of the front. The implementation, together with its verification on fields constructed to satisfy the balance exactly, is described in Appendix \ref{App:Implementation}.

\paragraph{Selection of kinetic states}
For each $\Delta t$, the loading and unloading branches are treated separately. A load step contributes a kinetic state $(f,V_N)$ when three conditions hold: the front lies in the measurement window; the front is sharp, with $G\ge5$; and $f$ and $V_N$ have the sign of the branch, positive on loading and negative on unloading. In addition, a branch is accepted only if the median of $G$ over the window is at least $10$, i.e. only if the transition proceeds by a single sharp front at all. The kinetic states of an accepted branch, $140$--$200$ load steps, are averaged into a representative state $(\bar{f},\bar{V}_N)$.

\paragraph{Fitting}
The representative states of both branches are fitted jointly to the threshold-linear relation
\begin{equation}\label{Eq:Kinetic_Law}
    V_N = M\,\mathrm{sgn}(f-f_0)\,\max\bigl(|f-f_0|-f_c,\,0\bigr),
\end{equation}
with mobility $M$, threshold $f_c$ and offset $f_0$. The offset collects any rate-independent shift common to both branches, whether from the measurement of the driving force or from an asymmetry between the forward and reverse transitions that the symmetric form cannot represent otherwise. Each branch is also fitted separately with its own mobility and threshold, $V_N=M\max(|f|-f_c,0)$, which reveals differences between the forward and reverse transitions. The fits use unweighted least squares, because weighting by the standard error of the velocity, which ranges over three decades between the slowest and fastest runs, would let the slowest runs alone determine the fit. The uncertainties of the parameters are obtained from the covariance of the least-squares estimate.

\section{Transition Regimes and Phase States}\label{Sec:Regimes_Phases}

A kinetic relation for a phase boundary presupposes that a single, sharp boundary exists, and a common kinetic relation for two specimens presupposes that the boundary separates the same phases in both. This section establishes for which loading rates the first holds, and shows that the second holds despite the different stress states of the specimens.

\subsection{Transition regimes}\label{Sec:Regimes}

The sharpness of the transition is measured by the front gradient $G$ introduced in Section \ref{Sec:Measurement}, and Table \ref{Tab:Front_Gradient} lists its median over the measurement window for all loading rates. Three regimes appear, at the same loading rates in both specimens.

For $\Delta t \ge 0.15$, the transition proceeds by a single sharp front, on loading and unloading, with median gradients between $12$ and $16$. The front nucleates at the loaded boundary, crosses the measurement window and is followed by the reverse transition on unloading. The gradient increases slightly as the loading becomes slower, because the viscous term then perturbs the transition layer less. At every rate, the gradients of the two specimens differ by less than $10\%$, which confirms that the matched discretization of Section \ref{Sec:Discretization} represents the transition layer in the same way in both. The withheld runs at $\Delta t=0.35$, $1.5$, $2$ and $3$ fall in this regime as well, with median gradients between $12$ and $15.5$.

At $\Delta t=0.05$, neither specimen develops a single front. The loading rate enters the
model only through the viscous term, $(\eta/\Delta t)(\tilde{J}_{n+1}-\tilde{J}_n)$, so a
smaller time step increases the viscous resistance to a change of $\tilde{J}$. At this
rate, the viscosity of phase transition no longer acts only within the transition layer but
affects the response of the whole specimen: $\tilde{J}$ lags the volumetric deformation
over large regions, which then transition partially and simultaneously. The median
gradient falls to between $1.2$ and $8.2$. A sharp-interface driving force cannot be assigned to such states. We refer to this regime as viscosity-dominated, and exclude it from the kinetic data.

At $\Delta t=0.1$, the fronts are still sharp, with median gradients of $10$--$13$, but the loading front moves markedly faster than the trend of the slower rates would suggest, whereas the unloading front continues to follow it. This rate thus marks the transition between the two regimes, and it is excluded from the calibration. 

The kinetic relation is therefore extracted from the regime $\Delta t\ge0.15$, which corresponds to front velocities $|V_N|\lesssim0.02$. That the boundary of this regime lies at the same loading rate in two specimens with different stress states and front geometries indicates that it is not set by the boundary-value problem. Section \ref{Sec:Single_Front_Limit} shows that it follows from the kinetic relation itself, combined with the stability limit of the phase ahead of the front.

\begin{table}[htbp]
    \centering
    \caption{Median front gradient $G$ over the measurement window, on loading and on
    unloading. Branches with a median below $10$ do not proceed by a single sharp
    front.}
    \label{Tab:Front_Gradient}
    \begin{tabular}{rcccc}
        \hline
        & \multicolumn{2}{c}{Square} & \multicolumn{2}{c}{Annulus} \\
        $\Delta t$ & Loading & Unloading & Loading & Unloading \\
        \hline
        $0.05$ & $2.5$  & $8.2$  & $1.2$  & $2.6$  \\
        $0.1$  & $10.1$ & $11.8$ & $10.2$ & $12.7$ \\
        $0.15$ & $12.1$ & $13.1$ & $12.3$ & $13.4$ \\
        $0.25$ & $13.1$ & $13.7$ & $13.4$ & $14.0$ \\
        $0.5$  & $13.7$ & $14.2$ & $14.1$ & $14.6$ \\
        $1$    & $14.3$ & $14.7$ & $14.8$ & $15.1$ \\
        $5$    & $14.0$ & $14.8$ & $15.4$ & $15.6$ \\
        $10$   & $14.9$ & $15.4$ & $15.4$ & $15.8$ \\
        $100$  & $15.0$ & $15.2$ & $15.5$ & $15.8$ \\
        \hline
    \end{tabular}
\end{table}

\subsection{Phase states}\label{Sec:Phases}

The mobility estimate of Eq. \ref{Eq:Mobility_Estimate} depends on the structure of the
transition layer, and in particular on the jump of the nonlocal volume ratio across it. Since the coupling term keeps $\tilde{J}$ close to $J$ in the bulk phases, this jump is set by the volume ratios of the two phases. A common mobility for the two specimens therefore requires that they transition between the same phases. 

The stress states at the front, however, differ markedly between the specimens, as Table \ref{Tab:Phases} shows for $\Delta t=1$. In the square, the deformation is uniaxial,
with $F_{11}=1$. In the annulus, the hoop stretch at the front ranges from $1.04$ to
$1.33$ across the measurement window, and the normal traction at the front is $15$--$17\%$
more compressive than in the square. Despite these differences, the volume ratios of the two phases agree closely. The values $J^{\pm}$ agree to within $0.004$, and the jump $[\![J]\!]$ differs by about $1\%$ between the specimens, on both branches. The hoop stretch is continuous across the front by the Hadamard condition of Eq. \ref{Eq:Hadamard}, and the annulus accommodates it by a correspondingly smaller radial stretch, so that $J=F_{RR}F_{\Theta\Theta}$ takes the same values as $J=F_{22}$ in the square.

\begin{table}[htbp]
    \centering
    \caption{Phase states at the front for $\Delta t=1$, as medians over the measurement
    window: volume ratio of the rarefied ($J^+$) and densified ($J^-$) phases at the front,
    its jump, and the normal traction at the front. The superscripts follow the fixed orientation of Section \ref{Sec:Driving_Force_Kinetics}, so that $+$ denotes the rarefied side on both branches.}
    \label{Tab:Phases}
    \begin{tabular}{lcccc}
        \hline
        & \multicolumn{2}{c}{Square} & \multicolumn{2}{c}{Annulus} \\
        & Loading & Unloading & Loading & Unloading \\
        \hline
        $J^+$               & $0.849$  & $0.879$  & $0.852$  & $0.881$  \\
        $J^-$               & $0.292$  & $0.311$  & $0.290$  & $0.307$  \\
        $[\![J]\!]$         & $0.557$ & $0.568$ & $0.562$ & $0.573$ \\
        Normal traction     & $-3.74$  & $-3.25$  & $-4.36$  & $-3.75$  \\
        \hline
    \end{tabular}
\end{table}

The phases are thus selected by the volumetric energy landscape of Eq. \ref{Eq:PsiC}--\ref{Eq:Coup_Grad}, and not by the stress state or the geometry of the specimen. Since the coupling term keeps $\tilde{J}$ close to $J$ in the bulk phases, the transition layer carries the same jump of $\tilde{J}$ in both specimens, and its gradient is the same to within $10\%$. The two conditions under which Eq.~\ref{Eq:Mobility_Estimate} predicts a common mobility are therefore met. This turns the comparison of the kinetic relations in Section \ref{Sec:Kinetic_Relation} into a test of a prediction: if the mobility is set by the transition layer, the two specimens must show the same mobility.

\section{Measuring the Driving Force}\label{Sec:Measuring_Force}

Before the kinetic relations of the two specimens can be compared, the driving force must be measured without a bias that depends on the specimen. This is not guaranteed for a curved front, where the fields vary with the radius on both sides of the front, nor for a graded material, in which the energy depends explicitly on position. This section compares the configurational-balance estimator of Section \ref{Sec:Diffuse_Layer} with two simpler alternatives on the curved front of the annulus. It then validates the estimator independently on the square, against the driving force inferred from the macroscopic reaction force.

\subsection{Estimators on a curved front}\label{Sec:Estimators_Annulus}

Table \ref{Tab:Estimators} compares, for the annulus at $\Delta t=1$, three estimators applied to the same simulation. The first averages the bulk fields over bands on either side of the front, which is exact for the uniform phases of a flat front. The second is the extrapolation-based estimator described in Remark \ref{Rmk:Extrapolation}. The third is the configurational-balance estimator of Eq. \ref{Eq:Driving_Force_Exact}. They are compared with the square at the same loading rate, where the front moves at nearly the same speed: $2.9$ and $2.8\times10^{-3}$ on loading and unloading in the square, and $2.8$ and $2.6\times10^{-3}$ in the annulus. The mean of the loading and unloading driving forces, the midpoint, measures a rate-independent shift common to both branches. Half their difference, the half-width, carries the rate-dependent, dissipative part of the response.

\begin{table}[htbp]
    \centering
    \caption{Mean driving force over the measurement window at $\Delta t=1$, with its
    midpoint $(\bar{f}_{\mathrm{load}}+\bar{f}_{\mathrm{unload}})/2$ and half-width
    $(\bar{f}_{\mathrm{load}}-\bar{f}_{\mathrm{unload}})/2$. Square: configurational
    balance, Eq.~\ref{Eq:Flat_Balance}. Annulus: three estimators applied to the same
    simulation.}
    \label{Tab:Estimators}
    \begin{tabular}{lcccc}
        \hline
        & Square & \multicolumn{3}{c}{Annulus} \\
        & Eq.~\ref{Eq:Flat_Balance} & Band averages & Extrapolated
        & Eq.~\ref{Eq:Driving_Force_Exact} \\
        \hline
        Loading $\bar{f}$   & $+0.136$ & $+0.369$ & $+0.175$ & $+0.141$ \\
        Unloading $\bar{f}$ & $-0.138$ & $+0.063$ & $-0.095$ & $-0.135$ \\
        Midpoint            & $-0.001$ & $+0.216$ & $+0.040$ & $+0.003$ \\
        Half-width          & $0.137$  & $0.153$  & $0.135$  & $0.138$  \\
        \hline
    \end{tabular}
\end{table}

Band averages fail on the curved front. The bulk fields vary with the radius on both sides of the front, so averages taken two to five element sizes away from it misrepresent the jump at the front. The resulting driving force even has the wrong sign on unloading. Extrapolating the bulk fields to the front removes most of this error, but leaves a rate-independent offset of about $0.035$ on both branches, close to half of the threshold force of the kinetic relation. As explained in Remark \ref{Rmk:Extrapolation}, the offset originates in the extrapolation of $\Psi_{\mathrm{b}}$ and $F_{RR}$ into the densified phase, where the driving force is a small difference of two terms of order unity.

The configurational-balance estimator removes the offset. On both branches it agrees with the square to within $0.005$, and its midpoint falls to $0.003$. Its half-width, $0.138$, is the same as that of the square and of the extrapolated estimator. The estimators thus differ in the rate-independent shift, not in the dissipative part of the response. Such a shift does not change the mobility, but it moves the threshold of the kinetic relation. In a comparison of specimens it would therefore appear as a geometry-dependent threshold, which could easily be mistaken for a physical effect of the curvature or the stress state. The two corrections that distinguish the circular front are both small. The line tension contributes
$\Gamma/R_f\approx0.006$--$0.008$, with $\Gamma\approx0.004$--$0.005$, and the gradation of the bulk modulus contributes $0.007$--$0.008$. Both are nevertheless of the same order as the differences between specimens that a test of geometry independence must resolve, and both are contained in Eq. \ref{Eq:Driving_Force_Exact} exactly.

\subsection{Validation against the reaction force}\label{Sec:Reaction_Force_Check}

The comparison above shows that the estimators differ, but not which one is correct. The square provides an independent check. Its stress is uniform, so the reaction force of the specimen gives the stress $P$ at the front. The one-dimensional bulk response of Section \ref{Sec:Bar_Theory} then gives the driving force of the uniform phases at that stress, $f\bigl(P;\kappa(y_f)\bigr)$ of Eq.~\ref{Eq:Driving_Force_1D}, evaluated with the bulk modulus at the current position of the front. This value uses only the boundary force and the bulk energy. The configurational-balance estimator, in contrast, uses only the fields near the front.

\begin{table}[htbp]
    \centering
    \caption{Square: driving force measured at the front by the configurational balance,
    Eq.~\ref{Eq:Flat_Balance}, against the driving force inferred from the reaction
    force through the bulk response, Eq.~\ref{Eq:Driving_Force_1D}. Means over the
    measurement window, and the mean and root-mean-square of their difference over the
    individual load steps.}
    \label{Tab:Reaction_Force_Check}
    \begin{tabular}{rlcccc}
        \hline
        $\Delta t$ & Branch & $f$, front & $f$, reaction force
        & Mean difference & RMS difference \\
        \hline
        $0.15$ & loading   & $+0.5041$ & $+0.5038$ & $+0.0004$ & $0.0007$ \\
               & unloading & $-0.5316$ & $-0.5319$ & $+0.0003$ & $0.0005$ \\
        $0.25$ & loading   & $+0.3589$ & $+0.3585$ & $+0.0004$ & $0.0007$ \\
               & unloading & $-0.3559$ & $-0.3562$ & $+0.0003$ & $0.0005$ \\
        $1$    & loading   & $+0.1356$ & $+0.1352$ & $+0.0004$ & $0.0007$ \\
               & unloading & $-0.1383$ & $-0.1385$ & $+0.0002$ & $0.0006$ \\
        $10$   & loading   & $+0.0788$ & $+0.0781$ & $+0.0007$ & $0.0010$ \\
               & unloading & $-0.0765$ & $-0.0762$ & $-0.0003$ & $0.0008$ \\
        $100$  & loading   & $+0.0641$ & $+0.0687$ & $-0.0046$ & $0.0152$ \\
               & unloading & $-0.0548$ & $-0.0568$ & $+0.0021$ & $0.0095$ \\
        \hline
    \end{tabular}
\end{table}

The two measurements agree closely, as Table \ref{Tab:Reaction_Force_Check} shows. For
$0.15\le\Delta t\le10$, their mean difference over the measurement window is below $10^{-3}$. Their root-mean-square difference over the individual load steps is at most $10^{-3}$, so the agreement holds for every step and not only on average. It also holds over the whole range of driving forces sampled, from about $0.08$ at $\Delta t=10$, just above the threshold of the kinetic relation, to about $0.53$ at $\Delta t=0.15$. At $\Delta t=100$, the mean difference remains below $0.005$, while the values of individual steps scatter by up to $0.015$. At this slowest rate, the front moves in distinct jumps between nearly static states, and the reaction force oscillates with them.

The configurational balance thus recovers, from the fields near the front, the driving force that the bulk energy assigns to the macroscopic stress state, including the contribution of the gradation. The estimator used for the annulus is the same balance, extended by the hoop term. Together with its agreement with the square in Table \ref{Tab:Estimators}, this validation establishes that the driving forces entering the comparison of the kinetic relations are free of a bias that depends on the specimen.

\section{Kinetic Relation}\label{Sec:Kinetic_Relation}

The two specimens transition between the same phases, through transition layers of the same structure. By Eq. \ref{Eq:Mobility_Estimate}, they should therefore follow the same kinetic relation, although they differ in the stress state, in the geometry and length of the front, and in the way the front velocity varies during a run. This section tests that prediction. It first presents the kinetic states, then compares the kinetic relations fitted to them, and finally uses the relation calibrated on each specimen to predict the other.

\subsection{Kinetic states}\label{Sec:Kinetic_States}

\begin{figure}[htbp]
    \centering
    \begin{minipage}{0.49\textwidth}
        \centering
        \includegraphics[width=\textwidth]{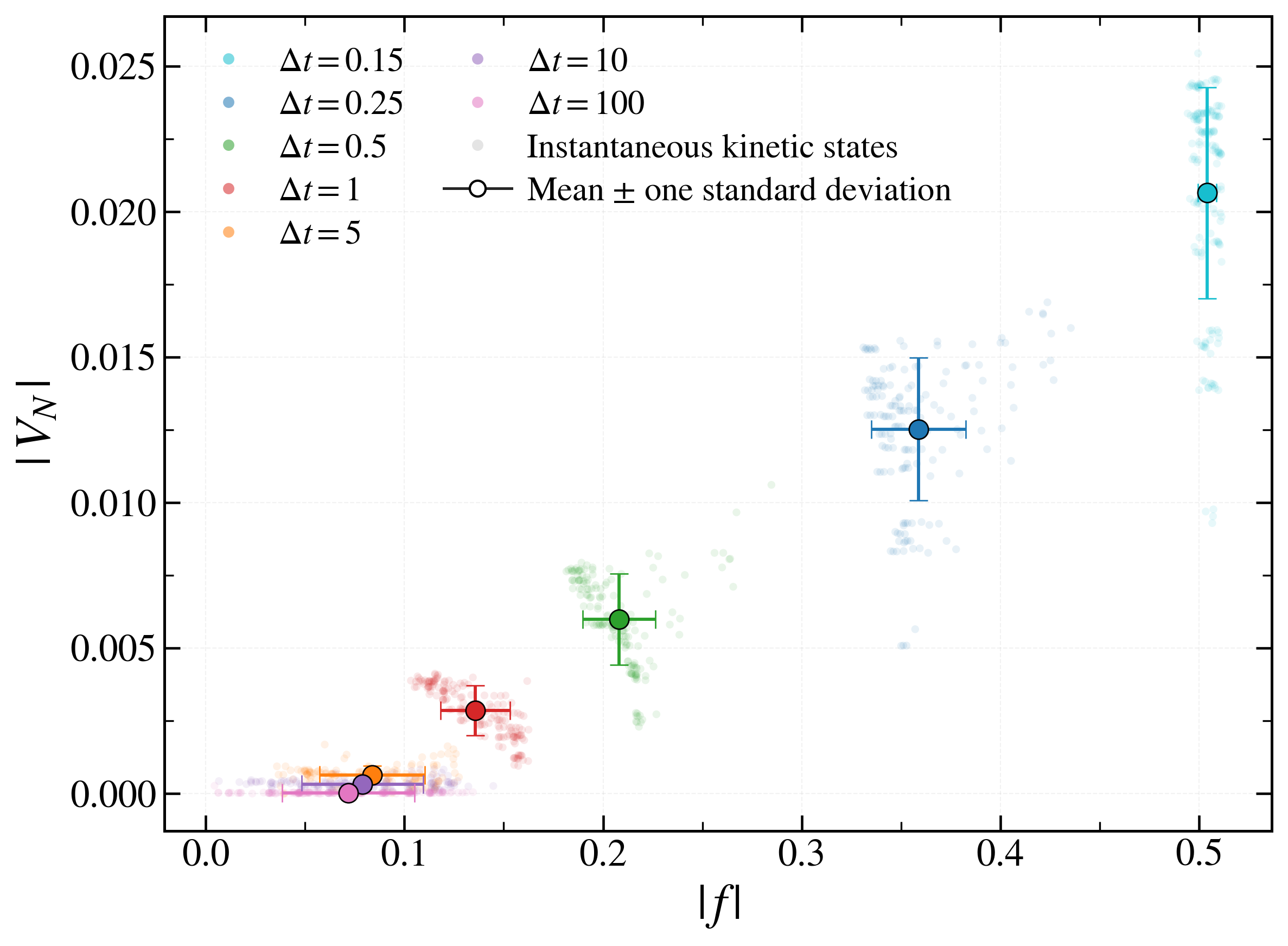}\\
        (a)
    \end{minipage}\hfill
    \begin{minipage}{0.49\textwidth}
        \centering
        \includegraphics[width=\textwidth]{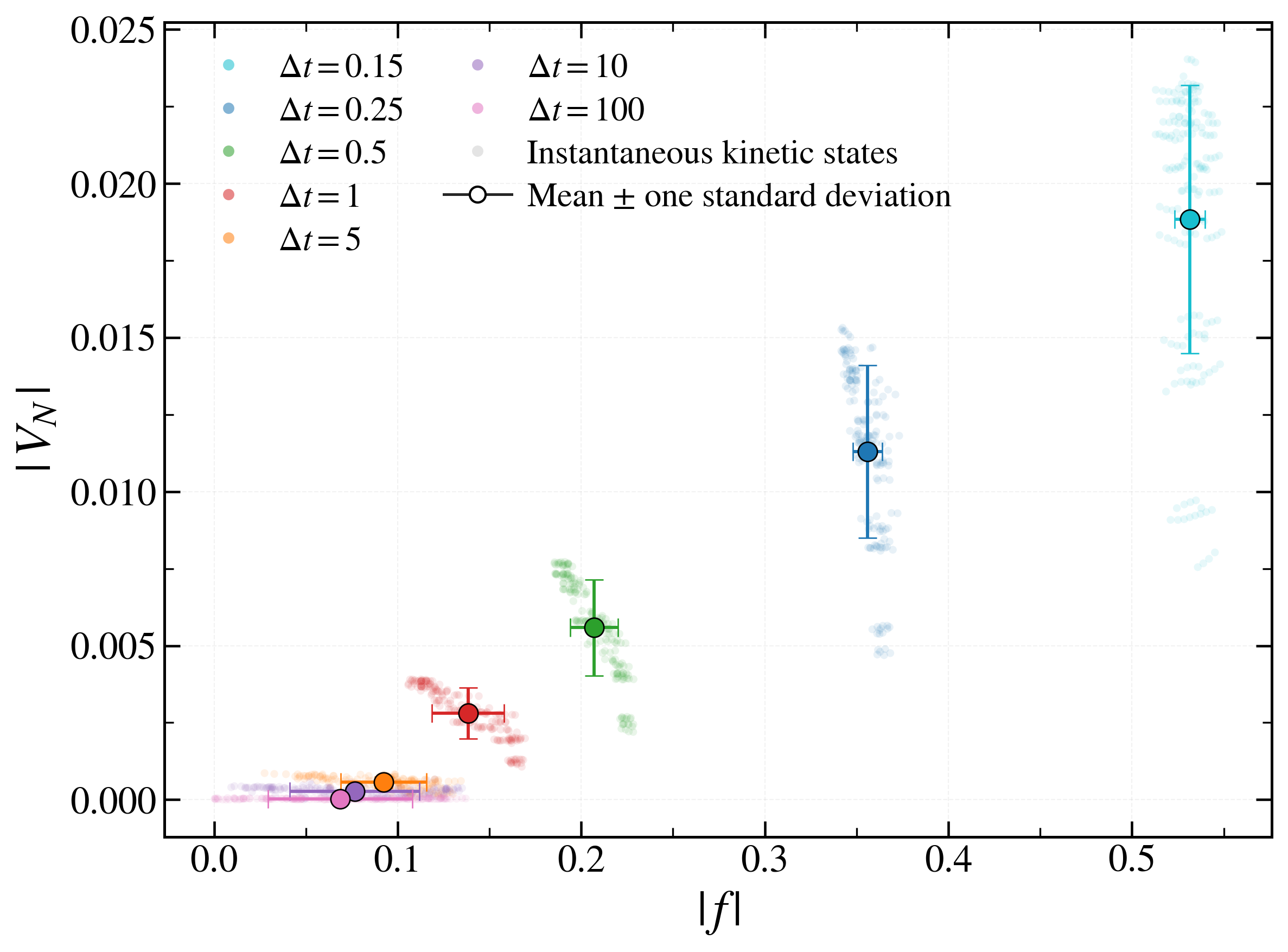}\\
        (b)
    \end{minipage}\\[6pt]
    \begin{minipage}{0.49\textwidth}
        \centering
        \includegraphics[width=\textwidth]{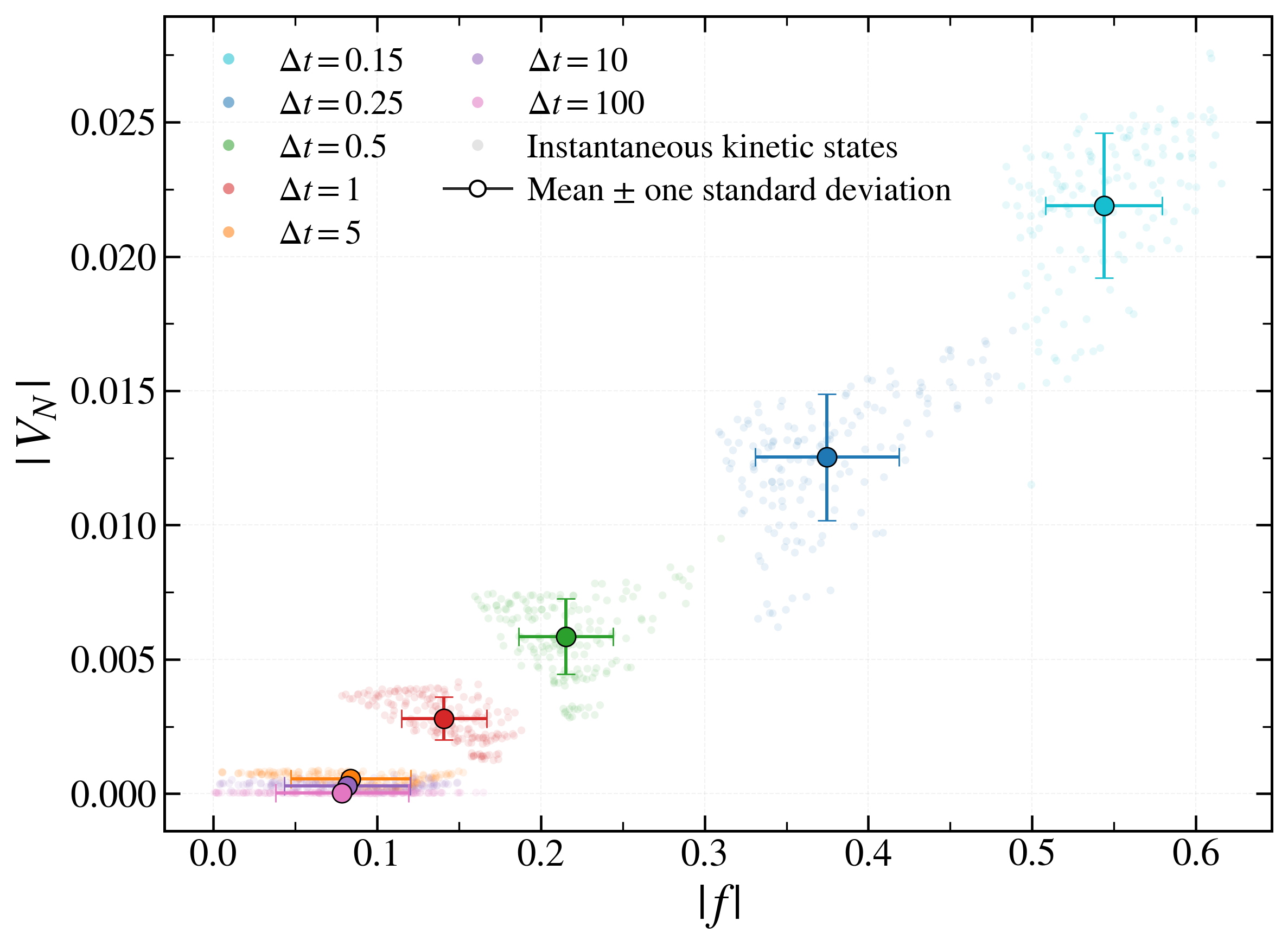}\\
        (c)
    \end{minipage}\hfill
    \begin{minipage}{0.49\textwidth}
        \centering
        \includegraphics[width=\textwidth]{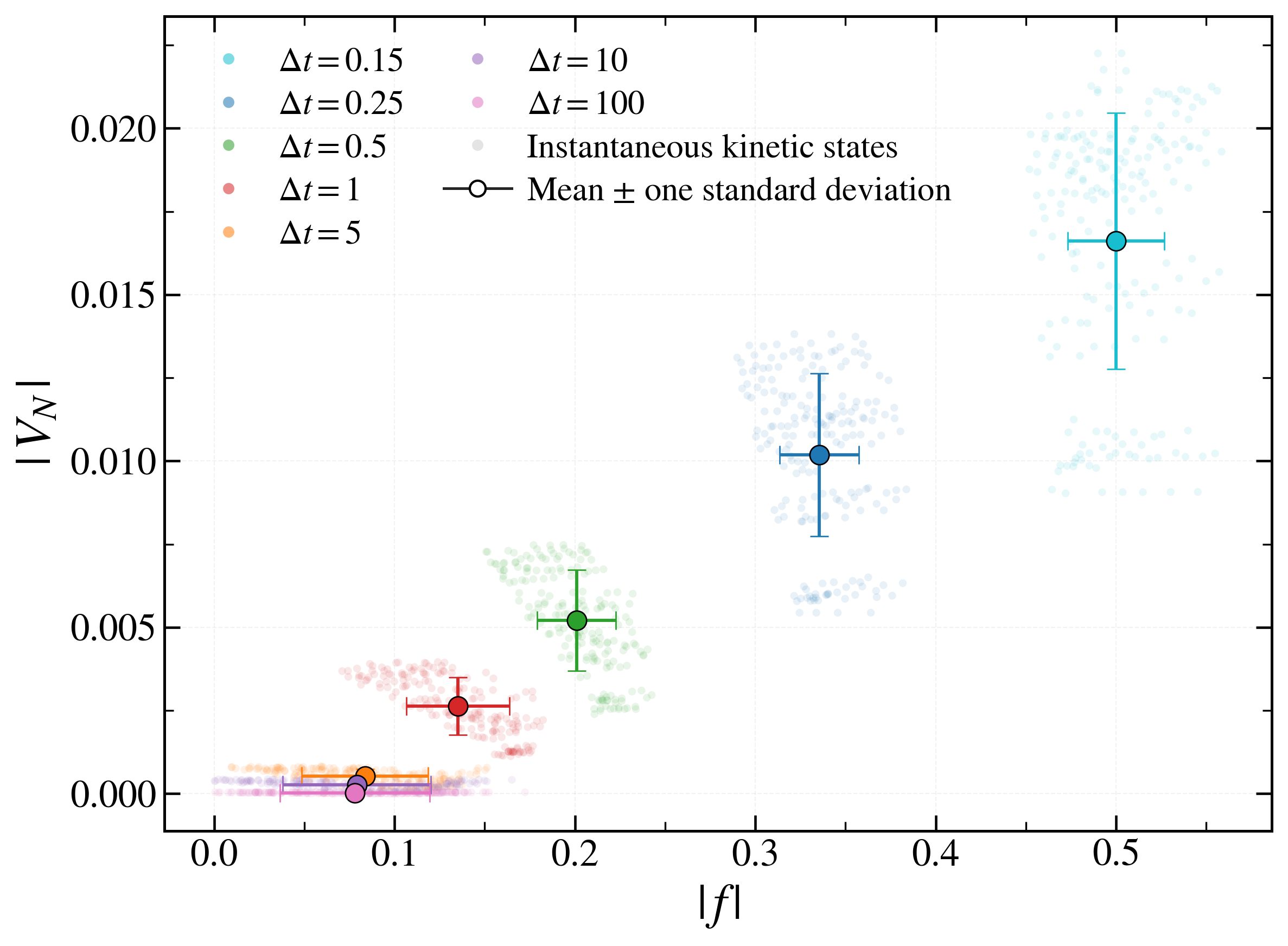}\\
        (d)
    \end{minipage}
    \caption{Kinetic states measured at every load step (small symbols) and the
    representative states formed from them (mean $\pm$ one standard deviation), for each
    calibration rate: (a)~square, loading; (b)~square, unloading; (c)~annulus, loading;
    (d)~annulus, unloading. Unloading states are shown as magnitudes.}
    \label{Fig:States}
\end{figure}

Fig. \ref{Fig:States} shows the kinetic states measured at every load step, together with the representative states formed from them. At each loading rate, the instantaneous states form a cloud whose extent reflects the discrete advance of the front described in Section \ref{Sec:Measurement}. Near the threshold, at $\Delta t\ge5$, the velocity varies little, while the driving force scatters by about $\pm0.04$ around its mean. At faster rates the clouds differ in shape between the specimens. In the square, the phases are uniform and the driving force is nearly constant during a run, so the scatter is mainly in the velocity. In the annulus, the front slows down as it moves outward, by about $30\%$ across the measurement window, and the driving force decreases with it. This deceleration is kinematic: the radial counterpart of the bar, formulated in Appendix \ref{App:Radial_Bar}, requires the front to slow down by $28\%$ across the window at a constant loading rate. The clouds are then elongated along the kinetic relation itself, so that a single run of the annulus samples a segment of the relation rather than a single point.

The representative states are listed in Table \ref{Tab:States}. Over the calibration rates, the front velocity spans almost three decades, from $3\times10^{-5}$ at $\Delta t=100$ to about $2\times10^{-2}$ at $\Delta t=0.15$, and each representative state is the mean of $139$ to $201$ load steps. At equal $\Delta t$, the front velocities of the two specimens are similar but not identical, differing by up to about $12\%$, because the velocity is set by the loading rate together with the geometry of the specimen. The specimens are therefore compared in the $(f,V_N)$ plane, not at equal loading rate.

\begin{table}[htbp]
    \centering
    \caption{Representative kinetic states: mean driving force and mean front velocity
    over the measurement window. Unloading values are magnitudes.}
    \label{Tab:States}
    \footnotesize
    \begin{tabular}{rcccccccc}
        \hline
        & \multicolumn{4}{c}{Square} & \multicolumn{4}{c}{Annulus} \\
        & \multicolumn{2}{c}{Loading} & \multicolumn{2}{c}{Unloading}
        & \multicolumn{2}{c}{Loading} & \multicolumn{2}{c}{Unloading} \\
        $\Delta t$ & $\bar{f}$ & $\bar{V}_N\;(\times10^{-3})$ & $|\bar{f}|$ & $|\bar{V}_N|\;(\times10^{-3})$
                   & $\bar{f}$ & $\bar{V}_N\;(\times10^{-3})$ & $|\bar{f}|$ & $|\bar{V}_N|\;(\times10^{-3})$ \\
        \hline
        $0.15$ & $0.504$ & $20.65$ & $0.532$ & $18.83$ & $0.544$ & $21.90$ & $0.500$ & $16.62$ \\
        $0.25$ & $0.359$ & $12.53$ & $0.356$ & $11.30$ & $0.375$ & $12.53$ & $0.336$ & $10.19$ \\
        $0.5$  & $0.208$ & $6.00$  & $0.207$ & $5.59$  & $0.215$ & $5.86$  & $0.201$ & $5.21$  \\
        $1$    & $0.136$ & $2.86$  & $0.138$ & $2.81$  & $0.141$ & $2.81$  & $0.135$ & $2.63$  \\
        $5$    & $0.084$ & $0.641$ & $0.092$ & $0.565$ & $0.084$ & $0.557$ & $0.084$ & $0.527$ \\
        $10$   & $0.079$ & $0.327$ & $0.077$ & $0.280$ & $0.082$ & $0.295$ & $0.079$ & $0.260$ \\
        $100$  & $0.072$ & $0.032$ & $0.069$ & $0.029$ & $0.079$ & $0.029$ & $0.078$ & $0.026$ \\
        \hline
    \end{tabular}
\end{table}

\subsection{A common kinetic relation}\label{Sec:Common_Relation}

\begin{figure}[h!]
    \centering
    \includegraphics[width=0.8\textwidth]{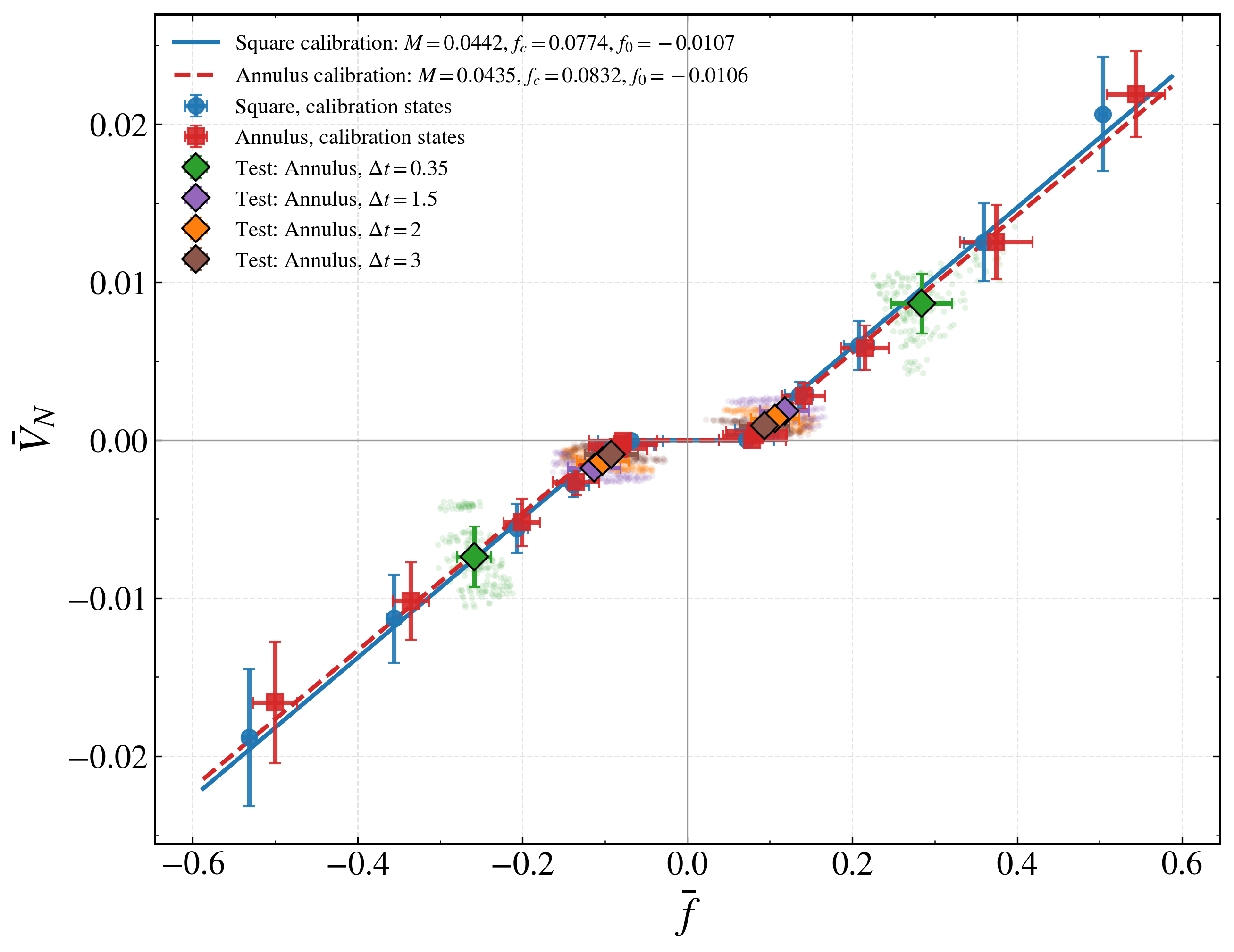}
    \caption{Representative kinetic states of the square (circles) and the annulus
    (squares), mean $\pm$ one standard deviation, with loading in the first quadrant and
    unloading in the third. Lines: joint fits of Eq. \ref{Eq:Kinetic_Law} to each
    specimen. Diamonds: annulus runs at $\Delta t=0.35$, $1.5$, $2$ and $3$, withheld from
    both calibrations, with their instantaneous states in the background.}
    \label{Fig:Kinetic}
\end{figure}

In the $(f,V_N)$ plane, the representative states of the square and the annulus fall on the same curve on both branches, as Fig. \ref{Fig:Kinetic} shows. The joint fits of the threshold-linear relation of Eq.~\ref{Eq:Kinetic_Law}, given in Table \ref{Tab:Fits}, quantify this. The mobilities of the two specimens agree to within $2\%$, which is $0.4$ standard errors. Their thresholds differ by $0.006$, which is $0.7$ standard errors. Their offsets, $f_0\approx-0.011$, are significantly different from zero but agree to within $10^{-4}$, which excludes a bias in the driving force that depends on the specimen. The branch-wise fits of Section \ref{Sec:Forward_Reverse} identify their origin: the thresholds of the two branches are nearly symmetric, with midpoints of $0.001$ and $0.004$, whereas the reverse mobility is $15$--$18\%$ lower. The symmetric form, which imposes a single mobility on both branches, compensates for this asymmetry by the offset. The two specimens thus follow the same kinetic relation within the accuracy of the data. This is the outcome predicted from the common structure of their transition layers in Section \ref{Sec:Phases}.

\begin{table}[htbp]
    \centering
    \caption{Joint fits of the threshold-linear kinetic relation,
    Eq.~\ref{Eq:Kinetic_Law}, to the representative states at $0.15\le\Delta t\le100$.
    Uncertainties are one standard error.}
    \label{Tab:Fits}
    \begin{tabular}{lcccc}
        \hline
        & $M$ & $f_c$ & $f_0$ & $R^2$ \\
        \hline
        Square  & $0.0442\pm0.0011$ & $0.0774\pm0.0054$ & $-0.0107\pm0.0038$ & $0.995$ \\
        Annulus & $0.0435\pm0.0013$ & $0.0832\pm0.0071$ & $-0.0106\pm0.0050$ & $0.992$ \\
        \hline
    \end{tabular}
\end{table}

The mobility can be compared with the estimate of Eq. \ref{Eq:Mobility_Estimate}, which
expresses it through the viscosity and the structure of the transition layer. With the median front gradient of Table~\ref{Tab:Front_Gradient}, the jump of the volume ratio of
Table \ref{Tab:Phases} and $\eta=5$, the estimate at $\Delta t=1$ is $M\approx0.035$--$0.038$, $15$--$20\%$ below the fitted values. The rate-dependent part of the kinetic relation is thus accounted for, to this accuracy, by the viscous dissipation in the transition layer. The common mobility of the two specimens reflects the common structure of their layers.

The same estimate shows why the relation is linear over most of the calibration range, and why it steepens at its fast end. The mobility is constant as long as the layer keeps its structure. As the loading rate increases, however, the layer broadens, with the median gradient falling from about $15$ at the slowest rates to $12$ at $\Delta t=0.15$. On loading, the plateau stress also approaches the spinodal of the rarefied phase, where, as Fig.~\ref{Fig:Bar_Response}(b) shows, the transition strain decreases. In the square, $\gamma_T$ falls from $0.561$ at the Maxwell stress to $0.533$ at $\Delta t=0.25$ and $0.503$ at $\Delta t=0.15$. Both changes make the layer less dissipative and raise the mobility. At $\Delta t=0.15$, Eq. \ref{Eq:Mobility_Estimate} evaluated with the measured gradient and transition strain gives $M\approx0.049$. This agrees within $2\%$ with the local mobility of the representative state, $\bar{V}_N/(\bar{f}-f_c)\approx0.048$, and is about $30\%$ above the estimate at $\Delta t=1$. The kinetic relation is therefore linear at slow and moderate rates and steepens as the transition approaches the spinodal. The consequences for the
macroscopic response are taken up in Section \ref{Sec:Single_Front_Limit}.

The continuum argument behind Eq. \ref{Eq:Mobility_Estimate} contains no threshold. The
fits nevertheless favor a nonzero threshold, $f_c\approx0.08$ in both specimens, over the
alternatives of Section \ref{Sec:Forward_Reverse}. The threshold accompanies the discrete
advance of the front described in Section \ref{Sec:Measurement}, and its agreement between
the specimens is established under matched discretization, with the same element size
and topology in both. We therefore regard the threshold as a property of the
regularized model at the given resolution of the transition layer. Unlike the mobility,
it is not claimed as an intrinsic property of the continuum.

\subsection{Forward and reverse transitions}\label{Sec:Forward_Reverse}

The joint relation of Eq. \ref{Eq:Kinetic_Law} uses a single mobility and threshold for both directions of motion. Separate fits of the two branches, listed in Table \ref{Tab:Branch_Fits}, show how well this symmetry holds. They reveal a small asymmetry common to both specimens. The mobility of the forward transition exceeds that of the reverse transition by $15\%$ in the square and $18\%$ in the annulus, and the reverse threshold is lower. On each branch, the two specimens again agree. Their mobilities differ by $2\%$ on loading and $5\%$ on unloading, and their reverse thresholds by $0.002$.

\begin{table}[htbp]
    \centering
    \caption{Separate fits of the forward (loading) and reverse (unloading) branches with
    $V_N=M\max(|f|-f_c,0)$, and the coefficients of determination of two alternative
    forms: a linear relation through the origin and a square-root relation with a
    threshold.}
    \label{Tab:Branch_Fits}
    \begin{tabular}{llccccc}
        \hline
        & & \multicolumn{3}{c}{Threshold-linear} & Linear & Square root \\
        & & $M$ & $f_c$ & $R^2$ & $R^2$ & $R^2$ \\
        \hline
        Square  & forward & $0.0468$ & $0.0751$ & $0.997$ & $0.914$ & $0.962$ \\
                & reverse & $0.0408$ & $0.0728$ & $0.999$ & $0.926$ & $0.962$ \\
        Annulus & forward & $0.0457$ & $0.0799$ & $0.996$ & $0.912$ & $0.961$ \\
                & reverse & $0.0388$ & $0.0713$ & $0.999$ & $0.919$ & $0.961$ \\
        \hline
    \end{tabular}
\end{table}

Part of the asymmetry follows from the mechanism of Section \ref{Sec:Common_Relation}. On loading, the plateau stress approaches the spinodal of the rarefied phase within the calibration range, so that the transition strain decreases and the forward mobility rises. On unloading, the densified phase remains far from its own spinodal, and the transition strain hardly changes. The symmetric relation of Eq. \ref{Eq:Kinetic_Law} describes both branches well away from the threshold. Near it, it does not capture the lower threshold and mobility of the reverse transition. This becomes visible in the slow unloading states of Section \ref{Sec:Cross_Prediction}. For loading histories in which reverse motion near the threshold matters, the branch-wise relations of Table \ref{Tab:Branch_Fits} are the better description.

The threshold-linear form describes all four branches with $R^2\ge0.996$ and a root-mean-square error of $1.3$--$4.9\times10^{-4}$ in the velocity. The alternatives describe the data systematically worse. A linear relation through the origin gives $R^2=0.91$--$0.93$, and a square-root relation with a threshold gives $R^2\approx0.96$, with root-mean-square errors three to ten times larger. The data thus support a nonzero threshold and favor the threshold-linear form over the alternatives considered, with a linear dependence above the threshold over the calibration range.

\subsection{Prediction across specimens}\label{Sec:Cross_Prediction}

If the kinetic relation does not depend on the specimen, the relation calibrated on one specimen must predict the other, including at loading rates used in neither calibration. We test this in both directions with the runs withheld from the calibration, at $\Delta t=0.35$, $1.5$, $2$ and $3$, which pass the quality criteria of Section \ref{Sec:Measurement}. For each representative state, inverting Eq. \ref{Eq:Kinetic_Law} gives the driving force that the calibrated relation requires at the measured velocity,
\begin{equation}\label{Eq:Predicted_Force} 
    f^{\mathrm{pred}} = f_0 + \mathrm{sgn}(V_N)\left(f_c+\frac{|V_N|}{M}\right),
\end{equation}
which is compared with the measured driving force. Force residuals are used rather than velocity residuals because, near the threshold, a small error in the force produces a large relative error in the velocity. Velocity residuals would therefore exaggerate the misfit of states that are in fact well described.

\begin{figure}
    \centering
    \begin{minipage}{0.49\textwidth}
        \centering
        \includegraphics[width=\textwidth]{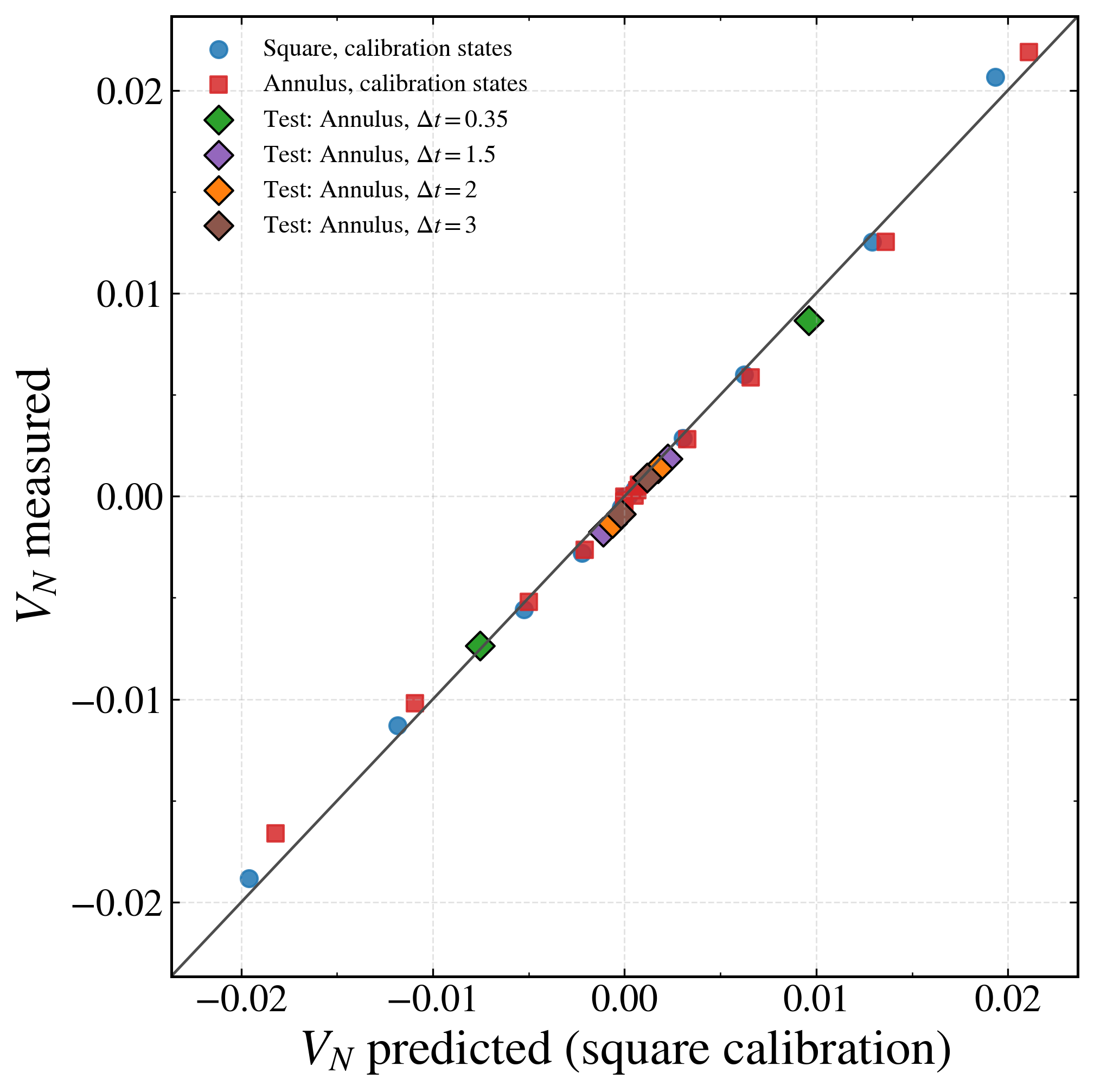}\\
        (a)
    \end{minipage}\hfill
    \begin{minipage}{0.49\textwidth}
        \centering
        \includegraphics[width=\textwidth]{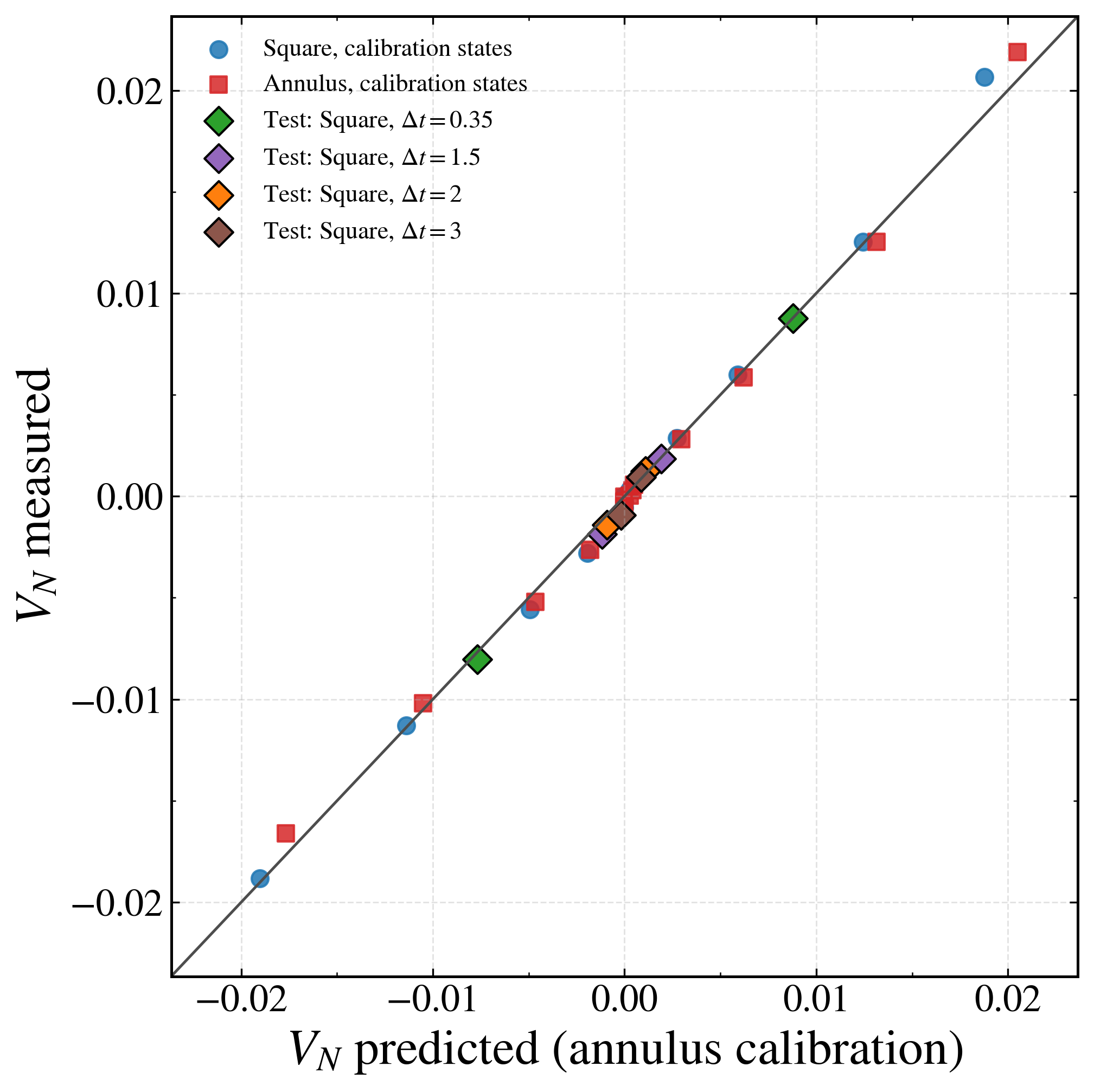}\\
        (b)
    \end{minipage}
    \caption{Measured front velocity against the velocity predicted by the kinetic
    relation calibrated on (a)~the square and (b)~the annulus, for the calibration
    states of both specimens and for the withheld runs of the other specimen at
    $\Delta t=0.35$, $1.5$, $2$ and $3$ (diamonds). The lines mark perfect agreement.}
    \label{Fig:Prediction}
\end{figure}

The predictions are shown in Fig. \ref{Fig:Prediction} and listed in Table \ref{Tab:Prediction}. In both directions, the withheld runs of the other specimen lie on the line of perfect agreement. Their force residuals have root-mean-square values of $0.013$ for the annulus predicted from the square and $0.010$ for the square predicted from the annulus. These are no larger than the residuals of the calibration states with respect to the same relations, $0.014$--$0.017$. The withheld runs are thus predicted within the scatter of the calibration data, and neither specimen is a privileged reference.

\begin{table}[htbp]
    \centering
    \caption{Force residuals $\bar{f}-f^{\mathrm{pred}}$ of the withheld runs, predicted
    from the kinetic relation calibrated on the other specimen,
    Eq.~\ref{Eq:Predicted_Force}, with their root-mean-square value and that of the
    calibration states.}
    \label{Tab:Prediction}
    \begin{tabular}{rcccc}
        \hline
        & \multicolumn{2}{c}{Annulus runs, square calibration}
        & \multicolumn{2}{c}{Square runs, annulus calibration} \\
        $\Delta t$ & Loading & Unloading & Loading & Unloading \\
        \hline
        $0.35$ & $+0.022$ & $-0.004$ & $-0.000$ & $+0.008$ \\
        $1.5$  & $+0.009$ & $+0.015$ & $+0.002$ & $+0.016$ \\
        $2$    & $+0.008$ & $+0.016$ & $-0.004$ & $+0.011$ \\
        $3$    & $+0.006$ & $+0.016$ & $-0.001$ & $+0.017$ \\
        \hline
        RMS, withheld runs     & \multicolumn{2}{c}{$0.013$} & \multicolumn{2}{c}{$0.010$} \\
        RMS, calibration states & \multicolumn{2}{c}{$0.014$--$0.017$} & \multicolumn{2}{c}{$0.016$--$0.017$} \\
        \hline
    \end{tabular}
\end{table}

The residuals have a structure that reflects what the comparison of Section \ref{Sec:Forward_Reverse} revealed. On loading, the residuals are small, except for a positive shift when the annulus is predicted from the square. That shift reflects the slightly higher threshold of the annulus, which is within the uncertainty of the fits. On unloading near the threshold, at $\Delta t\ge1.5$, the residuals are positive by $0.011$--$0.017$ in both directions. This shift is not a difference between the specimens, since the calibration states of each specimen deviate in the same way from their own symmetric relation. It is the reverse-branch asymmetry that the symmetric form of Eq. \ref{Eq:Kinetic_Law} does not capture. Within this limitation, which affects both specimens equally, the kinetic relation calibrated on either specimen predicts the other.

\section{From Kinetic Relation to Macroscopic Response}\label{Sec:Macroscopic}

The kinetic relation was measured at the front. If it is the sharp-interface description of the regularized material, it must also determine the macroscopic response. Combined with the bulk energy, it should therefore predict the force--displacement response of a specimen without any further input. We test this on the square, which is the one-dimensional bar of Section \ref{Sec:Bar_Theory}. All predictions use the branch-wise kinetic relations of the square in Table \ref{Tab:Branch_Fits} and the bulk energy of Eq. \ref{Eq:Psi_1D}. No parameter is adjusted.

\subsection{Plateau forces}\label{Sec:Plateau}

\begin{figure}[htbp]
    \centering
    \includegraphics[width=0.7\textwidth]{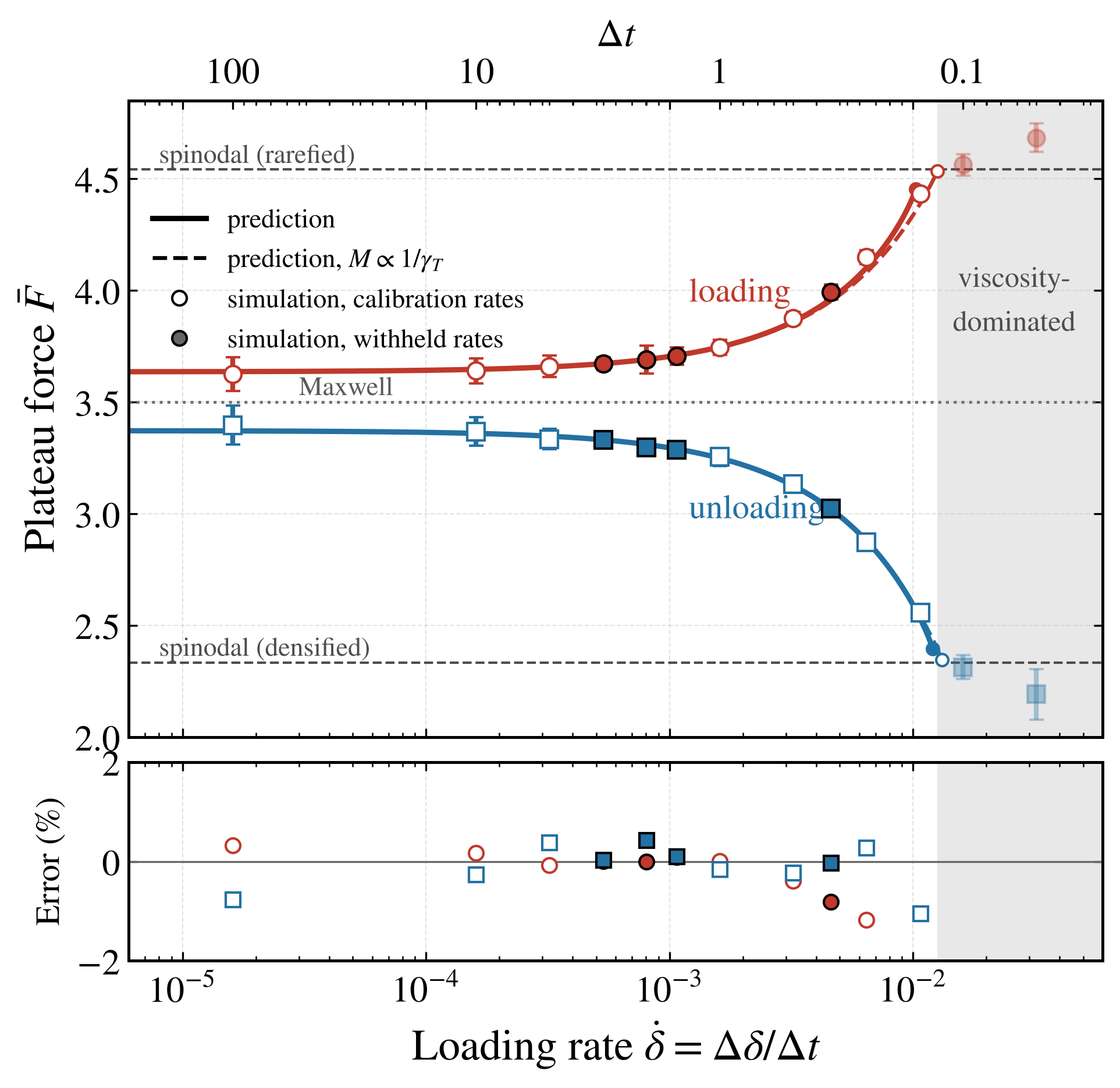}
    \caption{Plateau force of the square against the loading rate $\dot{\delta}=\Delta\delta/\Delta t$, with $\Delta t$ on the upper axis. Solid lines: prediction from the kinetic relation and the bulk energy, Eq.~\ref{Eq:Plateau_Condition}; dashed lines: the same with the mobility of Eq.~\ref{Eq:Layer_Mobility}, which scales with the inverse transition strain; dots mark where each prediction reaches the spinodal bound. Open symbols: simulations at the calibration rates; filled symbols: simulations at the withheld rates; faded symbols: simulations in the viscosity-dominated regime, without
    a single front. Dotted line: Maxwell stress; dashed horizontal lines: spinodals of the
    rarefied and densified phases, at $\kappa=0.95$. The shaded band marks loading rates above the critical rate of Eq.~\ref{Eq:Critical_Rate}, at which the viscosity of phase transition no longer acts only within the transition layer but affects the response of the whole
    specimen. Lower panel: relative difference between the constant-mobility prediction and
    the simulation.}
    \label{Fig:Plateau}
\end{figure}

While a single front propagates, the plateau stress follows from the plateau condition
of Eq. \ref{Eq:Plateau_Condition}. The loading rate fixes the front velocity, the kinetic
relation fixes the driving force at that velocity, and the bulk energy fixes the stress
at which the phases supply that driving force. Fig. \ref{Fig:Plateau} compares the plateau force predicted in this way with the median reaction force of the simulations while the front crosses the measurement window. For every rate at which Eq. \ref{Eq:Plateau_Condition} has a solution, on both branches, the prediction agrees with the simulation to within $1.2\%$, over nearly three decades of loading rate. This holds for the calibration rates and the withheld rates alike. The residuals show no trend with the rate or the branch. The kinetic relation measured at the front, combined with the bulk energy, thus determines the macroscopic plateau.

\subsection{Force--displacement response}\label{Sec:Force_Displacement}

The complete response follows from the one-dimensional problem of Eq. \ref{Eq:Bar_1D}, integrated over the loading protocol of the simulations, with nucleation where the parent phase first reaches its spinodal: on loading at the soft top edge, at $\bar{F}=4.52$, and on unloading at the stiff bottom edge, at $\bar{F}=2.44$. Where the length condition would drive the phase ahead of the front past its spinodal, the stress is held at the spinodal and the front advances as far as the length condition requires. Such stretches lie outside the regime in which the kinetic relation applies, and they are marked separately. 

\begin{figure}[h!]
    \centering
    \includegraphics[width=\textwidth]{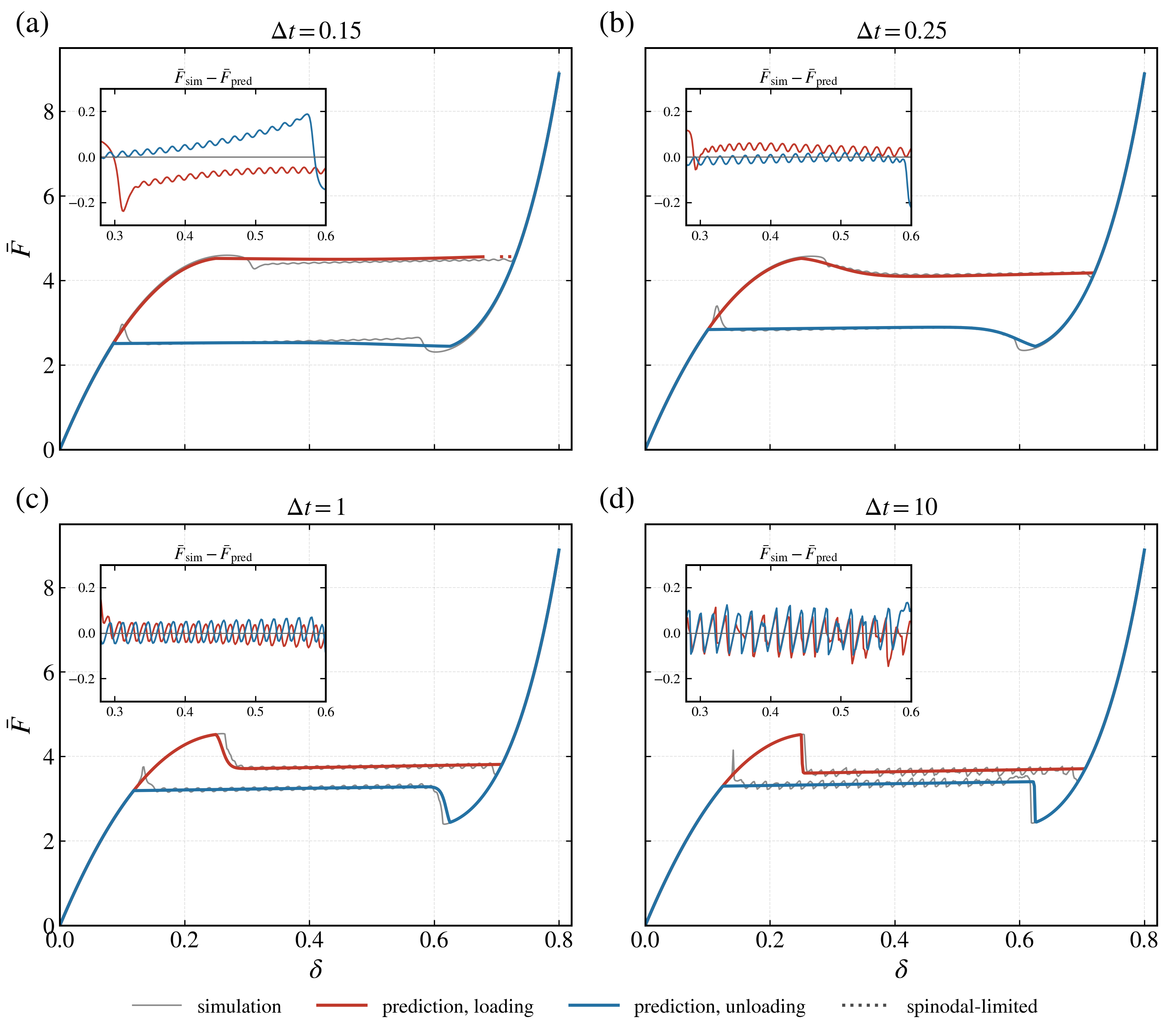}
    \caption{Force--displacement response of the square at (a)~$\Delta t=0.15$,
    (b)~$0.25$, (c)~$1$ and (d)~$10$: simulation, and prediction from the
    one-dimensional problem of Eq.~\ref{Eq:Bar_1D} with the measured kinetic relation and
    the bulk energy, on loading and on unloading. Dotted segments are spinodal-limited,
    i.e.\ the kinetic relation there requires a larger driving force than the phase ahead
    of the front can sustain. Insets: difference between simulation and prediction along
    the plateau.}
    \label{Fig:FD_Prediction}
\end{figure}

Fig. \ref{Fig:FD_Prediction} compares the predicted and simulated responses at four rates. At $\Delta t=1$ and $10$, the prediction reproduces the complete cycle: the elastic branch, the limit load and the drop of the force at nucleation, the rate-dependent plateau with the slight slope caused by the gradation of the bulk modulus, the onset of densification, the drop of the force at the onset of unloading, the reverse plateau, and the return to the elastic branch. The difference between prediction and simulation oscillates about zero along the plateau, following the discrete advance of the front. Over all rates with $\Delta t\ge0.25$, the relative root-mean-square difference is $0.9$--$2.6\%$ on loading and $2.3$--$3.9\%$ on unloading. It is dominated by these oscillations and by the force drops, while the median difference is $0.005$--$0.03$. At $\Delta t=0.25$, the plateau rises well above the Maxwell stress and the transition after the limit load becomes gradual. The prediction follows both, with a small constant offset.

Two features of the simulations lie outside the one-dimensional description. The simulated limit load exceeds the static spinodal, increasingly with the loading rate, from $4.53$ at $\Delta t=10$ to $4.60$ at $\Delta t=0.15$. The force at the onset of unloading undershoots it correspondingly, from $2.42$ to $2.31$. Both reflect the viscous lag of $\tilde{J}$ at nucleation, whereas the description nucleates at the spinodal regardless of the rate.

At $\Delta t=0.15$, the fastest rate with a single front, the prediction degrades. The loading plateau of the prediction lies about $0.06$ above that of the simulation, and near the stiff bottom edge it becomes spinodal-limited. The simulation, in contrast, keeps a sharp front down to the bottom, moving at a nearly constant velocity under a driving force of about $0.50$, which Section~\ref{Sec:Reaction_Force_Check} confirms independently. The discrepancy therefore lies in the kinetic relation, not in the simulation. At this rate, the linear relation underestimates the velocity of the front, so that its inversion requires a larger driving force than the simulation needs. This is the steepening of the kinetic relation identified in Section~\ref{Sec:Common_Relation}, and its consequence is examined next.

\subsection{Limit of single-front propagation}\label{Sec:Single_Front_Limit}

Under displacement control, the front has no choice of velocity: it must absorb the imposed displacement, $V_N=\dot{\delta}/\gamma_T$. A single front can do so only if the phase ahead of it can supply the driving force that the kinetic relation requires at that velocity. On loading, this driving force is bounded by the spinodal bound of Eq.~\ref{Eq:Spinodal_Bound}, $f_{\max}=0.557$ at $\kappa=0.95$. There is therefore a fastest loading rate that a single front can accommodate.

Near this limit, the decrease of the transition strain shown in Fig. \ref{Fig:Bar_Response}(b) has two opposing effects. A smaller transition strain forces the front to move faster at a given loading rate, and by Eq.~\ref{Eq:Mobility_Estimate} it also makes the transition layer less dissipative and the front more mobile. With a constant mobility, only the first effect is present, and the prediction reaches the spinodal bound at $\Delta t\approx0.154$, slightly before the last rate at which the simulation still shows a single front. When the mobility is allowed to scale with the inverse transition strain, as described in
Appendix \ref{App:Layer_Mobility}, the two effects cancel exactly, and the limit follows
in closed form as
\begin{equation}\label{Eq:Critical_Rate}
    \dot{\delta}_c = M\,\gamma_T^0\,\bigl(f_{\max}-f_c\bigr),
\end{equation}
where $\gamma_T^0=0.561$ is the transition strain at the Maxwell stress. The fastest rate that a single front can carry is thus the product of its mobility, the transition strain, and the largest excess driving force that the phase ahead can supply before losing stability. Each factor is measured independently: $M$ and $f_c$ from the kinetic data, and $\gamma_T^0$ and $f_{\max}$ from the bulk energy. Since the mobility scales as $1/\eta$, as shown in Section \ref{Sec:Loading_Rate}, the critical rate scales as $1/\eta$ as well, so that the limit is a critical value of $\eta\,\dot{\delta}$. Below it, the viscosity of phase transition acts only within the moving transition layer, where it sets the kinetic relation. Beyond it, the viscous term affects the response of the whole specimen, and the transition no longer proceeds through a single front. With the forward branch of the square, Eq. \ref{Eq:Critical_Rate} gives $\dot{\delta}_c=0.0127$, i.e.\ $\Delta t_c\approx0.127$. This lies between $\Delta t=0.15$, at which the simulation still shows a single front, and $\Delta t=0.1$, at which it departs from single-front behavior. The dashed curves of Fig. \ref{Fig:Plateau} show the corresponding prediction, which passes through the plateau at $\Delta t=0.15$ and reaches the spinodal at the limit of Eq. \ref{Eq:Critical_Rate}.

Beyond the limit, the simulations behave as Eq.~\ref{Eq:Critical_Rate} implies. At $\Delta t=0.1$, the loading front still exists but moves $34\%$ faster than the kinetic relation predicts in the square and $40\%$ faster in the annulus, as the phase ahead approaches its stability limit. At $\Delta t=0.1$ and $0.05$, the measured plateau forces, $4.56$ and $4.68$ on loading and $2.31$ and $2.19$ on unloading, lie beyond the spinodals, at $4.54$ and $2.33$. The viscous resistance to a change of $\tilde{J}$ then raises the stress beyond the stability limit of the phase ahead of the front, and that phase transitions throughout
the specimen instead of through a single front. This is the diffuse transition found in Section \ref{Sec:Regimes}. The boundary of the transition regimes is therefore not a separate phenomenon, but the end point of the kinetic relation. It lies at the same rate in both specimens because it is set by the mobility, the transition strain, the stability of the phases and the threshold. The first three are properties of the regularized material; the threshold is that of its present resolution.

\section{Conclusion}\label{Sec:Conclusion}

We have developed a procedure for extracting the kinetic relation of phase boundaries from simulations of a regularized continuum model, and applied it to a gradient-enhanced model of architected metamaterials in which collapse proceeds as a phase transition between a rarefied and a densified phase. The procedure measures the driving force on a transition layer of finite width and the velocity of the layer, selects the states in which the transition proceeds by a single sharp front, and fits a kinetic relation to them. Its results were validated against independent measurements and tested by predictions across specimens and across scales.

The driving force is obtained from the configurational force balance of the regularized model, integrated between positions in the bulk phases on either side of the front. The resulting expressions require no evaluation or extrapolation of the fields at the front, contain the curvature of the front and the gradation of the material exactly, and estimate their own discretization error through their spread over pairs of positions. On the curved front of the annulus, simpler estimators fail. Band averages give a driving force of the wrong sign on unloading. Extrapolation to the front leaves a rate-independent offset of about half of the threshold, which would appear as a spurious dependence of the kinetic relation on the geometry. The configurational-balance estimator removes both errors. In the square, the driving force it measures at the front agrees with that inferred from the reaction force through the bulk energy to within $10^{-3}$, step by step and over the whole range of driving forces sampled. The measured front velocity agrees with the kinematic requirement of the imposed loading to within a few percent.

With this estimator, the laterally confined square and the quarter annulus follow the same threshold-linear kinetic relation, although they differ in stress state, in the geometry and length of the front, and in the variation of the front velocity during a run. Their mobilities agree to within $2\%$, their offsets to within $10^{-4}$, and their thresholds within the uncertainty of the fits. The relation calibrated on either specimen predicts the other at loading rates used in neither calibration, within the scatter of the calibration data. The two specimens transition between the same phases, selected by the energy landscape rather than by the stress state, and the mobility is accounted for by the viscosity and the structure of the transition layer. Since the time step enters the discrete problem only together with viscosity, the mobility is inversely proportional to the viscosity. The relation is linear at slow and moderate rates, and steepens at the fastest rates, where the layer broadens and the transition strain decreases as the phase ahead of the front approaches its stability limit. The separate branches reveal a model asymmetry between the forward and reverse transitions, common to both specimens, which the symmetric form of the relation absorbs into its offset.

The extracted kinetic relation, combined with the bulk energy alone, predicts the macroscopic response. In the one-dimensional sharp-interface description of the square, it reproduces the plateau forces to within about $1\%$ over nearly three decades of loading rate, and the complete force--displacement cycle, including nucleation, propagation and the reverse transition, with no adjusted parameter. The same description predicts its own limit. A single front can accommodate the imposed deformation only as long as the driving force it requires does not exceed the value that the phase ahead can sustain before losing stability. This yields a critical loading rate in closed form, as the product of the mobility, the transition strain and the excess driving force available at the spinodal. The predicted limit lies between the last rate at which the simulations show a single front and the first at which they do not. Beyond it, the viscosity of phase transition no longer acts only within the transition layer but governs the response of the whole specimen, and the transition becomes diffuse.

The conclusions are subject to the scope of the study. Two specimens in plane strain were considered with a single set of material parameters and a single resolution of the transition layer. The mobility follows from the viscosity and the structure of the layer and is, in this sense, a property of the regularized material. The threshold accompanies the discrete advance of the front, and its agreement between the specimens was established for a common resolution. The symmetric form of the relation approximates the reverse branch near its threshold, and the closure to the macroscopic response was carried out for the square, whose deformation is uniaxial. 

These limitations point to the natural extensions of this work. The radial counterpart of the one-dimensional description would extend the macroscopic prediction to the annulus and to other axisymmetric problems. Fitting the kinetic relation in a form that accounts for the structure of the transition layer, with a mobility depending on the transition strain, would extend its validity up to the limit of single-front propagation. Applied to heterogeneous materials \cite{joshi2026influence}, the procedure would show how disorder modifies the effective kinetics, and applied to other energy landscapes and to three-dimensional fronts, it would test the generality of the relation. More broadly, the procedure applies to any regularized model in which a phase boundary is represented by a transition layer with viscous dissipation. It thus offers a route from simulations that resolve the layer to sharp-interface descriptions that can be used at structural scales, where resolving the layer is impractical.

\newpage

\appendix
\gdef\thesection{\Alph{section}}
\makeatletter
\renewcommand\@seccntformat[1]{Appendix \csname the#1\endcsname.\hspace{0.5em}}
\makeatother

\section{Derivation of Configurational Force Balance}\label{App:Config_Balance}

This appendix derives the configurational force balance of Eq. \ref{Eq:Config_Balance}, together with its radial form, Eq. \ref{Eq:Polar_Balance}, and the flat form used in Eq. \ref{Eq:Flat_Balance}. Index notation is used with respect to a Cartesian basis of the reference configuration, with summation over repeated indices and $(\cdot)_{,i} = \partial(\cdot)/\partial X_i$.

\paragraph{Divergence of Eshelby stress}

With the constitutive relations of Eq. \ref{Eq:Constitutive}, $\mathbf{P} = \partial\Psi/\partial\mathbf{F}$ and $\boldsymbol{\xi}_{\tilde{J}} = \partial\Psi/\partial\nabla\tilde{J}$, the Eshelby stress of Eq. \ref{Eq:Eshelby_Gradient} has the components 

\begin{equation}\label{Eq:App_Sigma}
    \Sigma_{ij} = \Psi\,\delta_{ij} - F_{ki}P_{kj} - \tilde{J}_{,i}\,\xi_j,
\end{equation}

where $\xi_j$ are the components of $\boldsymbol{\xi}_{\tilde{J}}$. The energy depends on position through its arguments $\mathbf{F}$, $\tilde{J}$ and $\nabla\tilde{J}$, and explicitly through the graded bulk modulus. Its gradient is therefore

\begin{equation}\label{Eq:App_Grad_Psi}
    \Psi_{,i} = P_{kl}\,F_{kl,i} + \frac{\partial\Psi}{\partial\tilde{J}}\,\tilde{J}_{,i} + \xi_l\,\tilde{J}_{,li} + \left.\frac{\partial\Psi}{\partial X_i}\right|_{\mathrm{expl}}.
\end{equation}

The divergence of the second term of Eq. \ref{Eq:App_Sigma} follows from the compatibility of the deformation gradient, $F_{ki,j} = u_{k, ij} = F_{kj,i}$, and from mechanical equilibrium, $P_{kj,j} = 0$, which is the first of the field equations in Eq. \ref{Eq:Equilibrium}:

\begin{equation}\label{Eq:App_Div_Mandel}
    \left(F_{ki}P_{kj}\right)_{,j} = F_{ki,j}\,P_{kj} + F_{ki}\,P_{kj, j} = P_{kj}\,F_{kj,i}.
\end{equation}

The divergence of the third term is

\begin{equation}\label{Eq:App_Div_Gradient}
    \left(\tilde{J}_{,i}\,\xi_j\right)_{,j} = \tilde{J}_{,ij}\,\xi_j + \tilde{J}_{,i}\,\xi_{j,j}.
\end{equation}

Collecting Eqs. \ref{Eq:App_Grad_Psi}--\ref{Eq:App_Div_Gradient}, the terms in $P_{kj}F_{kj,i}$ and in $\xi_j\tilde{J}_{,ij}$ cancel, and

\begin{equation}\label{Eq:App_Div_Sigma}
    \Sigma_{ij,j} = \left(\frac{\partial\Psi}{\partial\tilde{J}} - \xi_{j,j}\right)\tilde{J}_{,i} + \left.\frac{\partial\Psi}{\partial X_i}\right|_{\mathrm{expl}}.
\end{equation}

This identity holds for any field satisfying mechanical equilibrium, independently of how $\tilde{J}$ evolves.

\paragraph{Configurational force balance}
The bracket in Eq. \ref{Eq:App_Div_Sigma} is the equilibrium part of the microforce balance of Eq. \ref{Eq:Microforce}, according to which $\partial\Psi/\partial\tilde{J} - \nabla\cdot\boldsymbol{\xi}_{\tilde{J}} = -\eta\,\dot{\tilde{J}}$. Hence

\begin{equation}\label{Eq:App_Config_Balance}
    \nabla\cdot\boldsymbol{\Sigma} = \left.\frac{\partial\Psi}{\partial\mathbf{X}}\right|_{\mathrm{expl}} - \eta\,\dot{\tilde{J}}\,\nabla\tilde{J},
\end{equation}

which is Eq. \ref{Eq:Config_Balance}. The bulk modulus enters only the Neo-Hookean energy of Eq. \ref{Eq:PsiC}, so the explicit dependence on position is $(\partial\Psi/\partial\kappa)\,\nabla\kappa = \frac{1}{2}(\ln J)^2\,\nabla\kappa$, as stated in Eq. \ref{Eq:Inhomogeneity_Force}. In a homogeneous material at rest, the configurational stress is therefore divergence free. Configurational forces arise only from inhomogeneities of the material and from dissipation, which here is confined to the moving transition layer.

\paragraph{Radial form}

For an isotropic material, the Mandel stress $\mathbf{F}^{\mathrm{T}}\mathbf{P}$ is symmetric, and the gradient contribution $\nabla\tilde{J}\otimes\boldsymbol{\xi}_{\tilde{J}}$ is symmetric because $\boldsymbol{\xi}_{\tilde{J}} = 2d\,\ell^2\,\nabla\tilde{J}$ is parallel to $\nabla\tilde{J}$. The Eshelby stress is therefore symmetric, and in polar coordinates $(R, \Theta)$ the radial components of its divergence reads

\begin{equation}\label{Eq:App_Polar_Div}
    \left(\nabla\cdot\boldsymbol{\Sigma}\right)_R = \frac{\partial\Sigma_{RR}}{\partial R} + \frac{1}{R}\frac{\partial\Sigma_{R\Theta}}{\partial\Theta} + \frac{\Sigma_{RR} - \Sigma_{\Theta\Theta}}{R}.
\end{equation}

For a radially symmetric front, the fields do not depend on $\Theta$, and $\Sigma_{R\Theta} = 0$. With $\nabla\kappa = (\mathrm{d}\kappa/\mathrm{d}R)\,\mathbf{E}_R$ and $\nabla\tilde{J} = \tilde{J}_{,R}\,\mathbf{E}_R$, the radial component of Eq. \ref{Eq:App_Config_Balance} becomes Eq. \ref{Eq:Polar_Balance}. The components of $\boldsymbol{\Sigma}$ that enter it follow from Eq. \ref{Eq:App_Sigma} as given in Eq. \ref{Eq:Sigma_Components}.

\paragraph{Flat form and the line averages of the square}

For a flat front with fields uniform along it, the component of Eq. \ref{Eq:App_Config_Balance} normal to the front involves only $\partial\Sigma_{NN}/\partial\zeta$, and its integration across the layer gives Eq. \ref{Eq:Flat_Balance}. In the square, the fields are not exactly uniform along the front near the lateral edges, so the tangential contribution $\partial\Sigma_{21}/\partial x$ to the vertical component of the balance does not vanish pointwise. Its average along a line of constant $y$, which is the quantity used in Section \ref{Sec:Measurement}, reduces to the difference of $\Sigma_{21}$ between the two lateral edges, and this difference vanishes. On these edges the natural boundary condition $\boldsymbol{\xi}_{\tilde{J}}\cdot\mathbf{N} = 0$ gives $\tilde{J}_{,1} = 0$, the roller condition $u_1 = 0$ gives $F_{12} = 0$, and the vanishing shear traction gives $P_{21} = 0$. With Eq. \ref{Eq:App_Sigma},

\begin{equation}\label{Eq:App_Sigma21}
    \Sigma_{21} = -F_{12}P_{11} - F_{22}P_{21} - 2d\,\ell^2\,\tilde{J}_{,2}\,\tilde{J}_{,1} = 0
\end{equation}

at both lateral edges. Eq. \ref{Eq:Flat_Balance} therefore holds exactly for the line-averaged fields, which is why the spread over line pairs in the square is below $10^{-3}$.

\section{Implementation of the measurements}\label{App:Implementation}

This appendix describes the measurement procedure summarized in Section \ref{Sec:Measurement}: the tracking of the front, the evaluation of its velocity and of the driving force, the verification of the driving-force estimators, and the selection of kinetic states. All quantities are evaluated at every load step from the converged finite element simulation.

\subsection{Front tracking}

The front is located as the position of the largest gradient of the nonlocal volume ratio averaged along the front, without a threshold on $\tilde{J}$. A threshold would place the front at a level set whose position within the transition layer depends on the values of $\tilde{J}$ in the two phases. These values differ between the loading and unloading branches, as Table \ref{Tab:Phases} shows. Let $r$ denote the propagation coordinate, $y$ in the square and $R$ in the annulus, and $\tau$ the coordinate along the front, $x$ in the square and $\Theta$ in the annulus. The averaged profile

\begin{equation}\label{Eq:App_Profile}
    \bar{J}(r) = \frac{1}{|\mathcal{T}|}\int_{\mathcal{T}}\tilde{J}(r,\tau)\,\mathrm{d}\tau
\end{equation}

is evaluated at $401$ positions along the propagation coordinate, each from $101$ samples along the front. Since uniform sampling in $\Theta$ at fixed $R$ is uniform in arc length, Eq. \ref{Eq:App_Profile} is the same line average in both specimens. In the annulus, the sampled radii are kept inside the polygonal outer boundary of the mesh, i.e.\ below $R_o\cos(\Delta\Theta/2)$, with $\Delta\Theta$ the angular size of an element. The procedure is summarized in Algorithm \ref{Alg:Tracking}. The magnitude $G$ of the largest gradient is recorded at every step and used in the selection of kinetic states.

\begin{algorithm}[htbp]
    \caption{Threshold-free front tracking at one load step.}
    \label{Alg:Tracking}
    \begin{algorithmic}[1]
        \State Evaluate the averaged profile $\bar{J}(r_k)$ of Eq.~\ref{Eq:App_Profile}
            at $401$ positions $r_k$, each from $101$ samples along the front.
        \State Compute $g_k=|\mathrm{d}\bar{J}/\mathrm{d}r|(r_k)$ by second-order finite
            differences.
        \State Find the local maxima of $g_k$ with $g_k\ge10^{-3}$, and discard those
            below $10\%$ of the largest maximum.
        \If{a front was located at the previous step}
            \State retain only the maxima within $0.2$ of its position, if any remain
        \EndIf
        \If{loading}
            \State select the maximum farthest along the forward direction $s$
        \Else
            \State select the maximum farthest against $s$
        \EndIf
        \State Refine the position by a parabola through the selected maximum and its
            two neighbors; record the front position $r_f$ and the front gradient
            $G=g_{\max}$.
    \end{algorithmic}
\end{algorithm}

The relative threshold of $10\%$ discards weak gradients in the bulk phases. When more than one significant maximum remains, as during the nucleation of the front or in the diffuse regime of Section \ref{Sec:Regimes}, the leading front in the current direction of motion is selected. Restricting the search to a window around the previous position prevents the tracked position from jumping between distant features from one step to the next.

\subsection{Front velocity}

At step $n$, the velocity is the slope of a straight line fitted by least squares to the front positions of the $11$ steps centered on $n$, multiplied by the sign $s$ of the forward direction, 

\begin{equation}\label{Eq:App_Velocity}
    V_N^{(n)} = s\,\frac{\displaystyle\sum_{k=n-5}^{n+5}\bigl(t_k - \bar{t}_n\bigr)\bigl(r_f^{(k)} - \bar{r}_f^{(n)}\bigr)}{\displaystyle\sum_{k=n-5}^{n+5}\bigl(t_k - \bar{t}_n\bigr)^2},
\end{equation}

where $\bar{t}_n$ and $\bar{r}_f^{(n)}$ are the means over the window. Steps with fewer than $5$ located positions in the window are discarded. The loading and unloading branches are treated separately, so that the window never spans the reversal of the loading.

\subsection{Driving force}

The fields entering the configurational-balance expressions are formed at the quadrature points and projected onto piecewise-constant functions. In the square, these are

\begin{equation}\label{Eq:App_Fields_Square}
    \Sigma_{yy} = \Psi - \left(\mathbf{F}^{\mathrm{T}}\mathbf{P}\right)_{22} - 2d\,\ell^2\,\tilde{J}_{,y}^2.
\end{equation}

In the annulus, they are $\Sigma_{RR}$ and $\Sigma_{\Theta\Theta} - \Sigma_{RR}$ of Eq. \ref{Eq:Sigma_Components}, together with $\frac{(\ln J)^2}{2}$. The radial components use the radial unit vector of the reference configuration, $\mathbf{E}_R = (\mathbf{X} - \mathbf{X}_c)/|\mathbf{X} - \mathbf{X}_c|$ with $\mathbf{X}_c$ the center of the annulus, and its orthogonal complement $\mathbf{E}_{\Theta}$. For a radially symmetric deformation, this basis also serves as the spatial basis of the two-point tensors $\mathbf{F}$ and $\mathbf{P}$. By the Hadamard condition of Eq. \ref{Eq:Hadamard}, only their radial components then jump across the front.

These fields are averaged along the front, over $51$ samples along the lines of constant $y$ in the square and over $\Theta$ on rings of constant $R$ in the annulus, at $121$ positions spanning $[r_f-5h,\, r_f+5h]$. The integrals of Eqs. \ref{Eq:Flat_Balance} and \ref{Eq:Driving_Force_Exact} are evaluated by the trapezoidal rule on these positions, as cumulative integrals, so that every pair of positions requires only a difference. The driving force is computed for the symmetric pairs $(A, B) = (r_f-2h-\tau,\; r_f+2h+\tau)$, with $37$ values of $\tau$ between $0$ and $3h$. It is multiplied by $s$, so that $f$ follows the fixed orientation of Section \ref{Sec:Driving_Force_Kinetics} in both specimens. The mean over the pairs is recorded as the driving force, and the standard deviation over the pairs as its spread. The driving force is evaluated only when the whole range $[r_f-5h,\, r_f+5h]$ lies inside the specimen.

\subsection{Verification on constructed fields}

Both estimators were verified on fields constructed to satisfy the balance exactly. For the circular front, the fields combined a prescribed dissipative force concentrated in a layer of width comparable to $\ell$, a line tension, a radial variation of the bulk fields of the form $a+b/R^2$, and the gradation of the bulk modulus, integrated through Eq. \ref{Eq:Polar_Balance}. The estimator recovered the prescribed driving force to five significant digits, with a spread of $2\times10^{-6}$ over the ring pairs. For the flat front, the fields combined a transition layer between the volume ratios of the two phases, a prescribed dissipative force and the gradation, integrated through the flat form of the balance. The estimator recovered the prescribed driving force to six significant digits, with a spread of $1\times10^{-6}$ over the line pairs, and separated the gradation term exactly. These tests confirm that the spreads of $10^{-3}$ and $0.013$--$0.016$ measured in the simulations, reported in Section \ref{Sec:Measurement}, arise from the discretization of the fields and not from the evaluation procedure. 

\subsection{Selection of kinetic states}

A load step contributes a kinetic state if the front lies in the measurement window of
Table~\ref{Tab:Correspondence}, if $G\ge5$, and if the driving force and the velocity
both have the sign of the branch. In the calibration runs, $71$--$100\%$ of the steps in
the window have $G\ge10$; the threshold $G=5$ removes the occasional steps at which the
located gradient is weak, which become frequent only in the diffuse regime at
$\Delta t=0.05$. A branch is accepted only if the median of $G$ over the measurement
window is at least $10$. At $\Delta t\le1$, every selected step has the sign of its branch.
At the slowest rates, the mean driving force lies only slightly above the threshold and
is comparable with its step-to-step scatter, and the front alternates between pinned and
moving states. Up to $17\%$ of the steps then have a velocity, and up to $15\%$ a driving
force, of the wrong sign. These steps are removed by the sign condition, which does not
reject the branch. The representative state of an accepted branch is the mean of its
kinetic states, and the standard deviations of the driving force and the velocity are
reported with it.

\section{Solution of 1D-Bar Problem}\label{App:Bar_Solver}

This appendix describes how the plateau condition of  Eq. \ref{Eq:Plateau_Condition} and the one-dimensional problem of Eq. \ref{Eq:Bar_1D} are solved for the predictions of Section \ref{Sec:Macroscopic}. Both use the bulk response of Section \ref{Sec:Bar_Theory}, evaluated once on a fine grid and then interpolated.

\subsection{Bulk response}

Since the function minimized in Eq. \ref{Eq:Psi_1D} is strictly convex in $\tilde{J}$, its minimizer $\tilde{J}^*(\lambda)$ is unique. It is the root of $\Psi_{\mathrm{NC}}'(\tilde{J}) - 2c\,(\lambda - \tilde{J}) = 0$, and it does not depend on the bulk modulus. The part of the bulk energy that does not involve $\kappa$,
\begin{equation}\label{Eq:App_A}
    A(\lambda) = \frac{\mu}{2}\left(\lambda^2 - 1 - 2\ln\lambda\right) + \Psi_{\mathrm{NC}}\bigl(\tilde{J}^*\bigr) + c\,\bigl(\lambda - \tilde{J}^*\bigr)^2,
\end{equation}
is therefore tabulated once, on $8001$ stretches between $0.15$ and $1.10$. Its derivative follows without differentiating $\tilde{J}^*$, because the derivative of the minimized function with respect to $\tilde{J}$ vanishes at the minimizer:
\begin{equation}\label{Eq:App_dA}
    A'(\lambda) = \mu\left(\lambda - \frac{1}{\lambda}\right) + 2c\,\bigl(\lambda - \tilde{J}^*\bigr).
\end{equation}
For a given bulk modulus, the bulk energy and the stress follow as $\Psi_{\mathrm{b}} = A + \frac{\kappa}{2}(\ln\lambda)^2$ and $P = A' + \kappa\ln\lambda/\lambda$. The stable branches are the ranges of stretch in which $\partial P/\partial\lambda > 0$. Their end points are the spinodals $P_L^{\mathrm{s}}$ and $P_H^{\mathrm{s}}$. On each branch, the stress is monotonic in the stretch, and $\lambda_L(P;\kappa)$, $\lambda_H(P;\kappa)$ and the Gibbs energies $G_L$ and $G_H$ are obtained by linear interpolation in $P$. The driving force $f(P;\kappa)$ and the transition strain $\gamma_T(P;\kappa)$ of Eqs. \ref{Eq:Driving_Force_1D} and \ref{Eq:dfdP} follow directly, and the Maxwell stress is the root of $f(P;\kappa) = 0$ between the spinodals.

\subsection{Plateau condition}

For a given loading rate, the plateau stress on loading is the root of 
\begin{equation}\label{Eq:App_Plateau_Residual}
    f(P;\kappa) - \left(f_c + \frac{\dot{\delta}}{M\,\gamma_T(P;\kappa)}\right) = 0,
\end{equation}
sought between the spinodal of the rarefied phase and the Maxwell stress. On unloading, the corresponding condition is sought between the Maxwell stress and the spinodal of the densified phase, with the parameters of the reverse branch. The root is found by bisection-type bracketing. If the residual does not change sign within the interval, the kinetic relation requires a driving force beyond the spinodal bound of Eq. \ref{Eq:Spinodal_Bound}, and no single-front plateau exists at the rate. The curves of Fig. \ref{Fig:Plateau} are computed in this way at $\kappa=0.95$. The plateau forces compared with the simulations use the bulk modulus at the middle of the measurement window.

\subsection{Graded bar}

For the graded bar, the stretches of the two phases are tabulated on $6000$ stresses between $-14$ and $0.6$ and $21$ values of the bulk modulus between $\kappa_{\min}$ and $\kappa_{\max}$. They are then interpolated linearly to $201$ positions along the height, following the gradation of Eq. \ref{Eq:Bulk_Grading}. From these, the cumulative integrals

\begin{equation}\label{Eq:App_Cumulative}
    \Lambda_L(P;y) = \int_0^{y}\lambda_L\bigl(P;\kappa(y')\bigr)\,\mathrm{d}y', \qquad
    \Lambda_H(P;y) = \int_1^{y}\lambda_H\bigl(P;\kappa(y')\bigr)\,\mathrm{d}y'
\end{equation}

are computed by the trapezoidal rule. For a given front position, the length condition of Eq. \ref{Eq:Bar_1D} then reads $\Lambda_L(P;y_f) + \Lambda_H(P;y_f) = 1 - \delta$. Its left-hand side increases monotonically with $P$, so the condition is solved for the stress by a single interpolation, without iteration. Homogeneous states use $\Lambda_L(P;1)$ or $\Lambda_H(P;0)$ alone.

The problem is integrated over the displacement history of the simulations, one load step at a time. Each step of length $\Delta t$ is divided into substeps of length at most $0.25$, over which the displacement is interpolated linearly. In each substep, the stress follows from the length condition at the current front position. The front position is then advanced by an explicit Euler step of the kinetic relation,
\begin{equation}\label{Eq:App_Euler}
    y_f \leftarrow y_f - \Phi\Bigl(f\bigl(P;\kappa(y_f)\bigr)\Bigr)\,\Delta t_{\mathrm{sub}},
\end{equation}
with $\Phi$ the branch-wise relation of Table \ref{Tab:Branch_Fits}: the forward branch for $f>f_c$, the reverse branch for $f<-f_c$, and $\Phi=0$ in between. The substep is short compared with the time over which the stress relaxes after nucleation, which keeps the explicit update stable.

The bar starts in the rarefied phase. On loading, the densified phase nucleates at the loaded edge, $y_f=1$, as soon as the stress reaches the spinodal of the rarefied phase there, $P_L^{\mathrm{s}}(\kappa_{\min})$, which is the least compressive spinodal along the bar. The front then propagates downward until $y_f=0$, after which the bar is densified throughout. On unloading, the rarefied phase nucleates at $y_f=0$ when the stress reaches the spinodal of the densified phase at the opposite edge, $P_H^{\mathrm{s}}(\kappa_{\max})$, which is the most compressive spinodal along the bar. The front then propagates upward until $y_f=1$.

If, in a substep, the length condition yields a stress beyond the spinodal of the phase ahead of the front, evaluated with the bulk modulus at the front, by more than $10^{-3}$, the kinetic relation cannot move the front fast enough to accommodate the imposed displacement. The stress is then held at that spinodal. The front position is set to the value at which the length condition holds at this stress, obtained by the same interpolation, and the kinetic update is applied from there. Such substeps are flagged, and the load steps containing them are shown as spinodal-limited in Fig. \ref{Fig:FD_Prediction}. The predicted reaction force is $\bar{F}=-P$ at the end of each load step. 

For the mobility of Eq. \ref{Eq:Layer_Mobility}, the transition strain is tabulated on the same grid of stresses and bulk moduli. The mobility is then evaluated at the current stress and the bulk modulus at the front, in both the plateau condition and the kinetic update. No other part of the procedure changes.

\section{Mobility dependent on the transition strain}\label{App:Layer_Mobility}

By Eq. \ref{Eq:Mobility_Estimate}, the mobility of a steadily moving transition layer varies inversely with the sharpness of the layer and with the jump of $\tilde{J}$ across it, which in the bulk phases is the transition strain $\gamma_T$. Of these two, only the transition strain follows from the bulk energy, through the one-dimensional response of Section \ref{Sec:Bar_Theory}. Retaining its variation at a fixed sharpness of the layer gives
\begin{equation}\label{Eq:Layer_Mobility}
    M(P) = M\,\frac{\gamma_T^0}{\gamma_T(P)},
\end{equation}
where $M$ is the fitted mobility and $\gamma_T^0=0.561$ the transition strain at the Maxwell stress, the limit of slow loading. This form adds no parameter and leaves the mobility unchanged where $\gamma_T\approx\gamma_T^0$. In the plateau condition of Eq. \ref{Eq:Plateau_Condition}, the front velocity is $V_N=\dot{\delta}/\gamma_T$, and the
excess driving force required by the threshold-linear relation is
\begin{equation}
    f-f_c = \frac{V_N}{M(P)}
          = \frac{\dot{\delta}}{\gamma_T(P)}\,\frac{\gamma_T(P)}{M\,\gamma_T^0}
          = \frac{\dot{\delta}}{M\,\gamma_T^0},
\end{equation}
independent of the transition strain at the current stress. The plateau stress therefore
reaches the spinodal of the rarefied phase, where $f=f_{\max}$, at the rate of Eq. \ref{Eq:Critical_Rate}. With a constant mobility, the required excess driving force, $\dot{\delta}/(M\gamma_T)$, instead grows as $\gamma_T$ decreases toward the spinodal, and the limit is reached too early, at $\Delta t\approx0.154$ instead of $0.127$.

With Eq. \ref{Eq:Layer_Mobility}, the predictions of Section \ref{Sec:Macroscopic} change
only at the fastest rates. At $\Delta t=0.15$, the loading plateau is predicted within $1.0\%$, and the one-dimensional problem of Eq.~\ref{Eq:Bar_1D} no longer reaches the spinodal bound, so the spinodal-limited segment of Fig.~\ref{Fig:FD_Prediction}(a) disappears. At $\Delta t\ge0.5$ the predictions are essentially unchanged, since the transition strain there is close to $\gamma_T^0$. At $\Delta t=0.25$, the plateau error grows from $1.2$ to $1.7\%$. The constant mobility, fitted over all calibration rates, already absorbs part of the variation of the transition strain, so that applying Eq. \ref{Eq:Layer_Mobility} on top of it overcorrects at intermediate rates. A consistent description would fit the kinetic relation directly in the form $V_N=M\gamma_T^0(f-f_c)/\gamma_T(P)$, with the same number of parameters. The broadening of the layer at fast rates, which raises the mobility further, is not captured by Eq. \ref{Eq:Layer_Mobility}, since its sharpness does not follow from the bulk energy alone.

\section{Radial counterpart of the one-dimensional bar}\label{App:Radial_Bar}

This appendix formulates for the quarter annulus the counterpart of the one-dimensional problem of Eq. \ref{Eq:Bar_1D}. In the square, the stress is uniform, and compatibility reduces to a scalar length condition. In the annulus, the deformation is radially symmetric but the stress varies with the radius, so that compatibility and equilibrium must be imposed separately. The formulation is not solved here; its kinematic consequence is compared with the simulations at the end.

\subsection{Kinematics and compatibility}

Let $r(R,t)$ be the current radius of the material ring at the reference radius $R$. The radial and hoop stretches and the volume ratio are
\begin{equation}\label{Eq:App_Radial_Kinematics}
    F_{RR} = \frac{\partial r}{\partial R}, \qquad F_{\Theta\Theta} = \frac{r}{R}, \qquad J = F_{RR}\,F_{\Theta\Theta},
\end{equation}
with the boundary conditions $r(R_i) = R_i + \delta$ and $r(R_o) = R_o$ of Section \ref{Sec:Specimens}. In a two-phase state, the densified phase occupies $R_i \le R \le R_f$, next to the loaded surface, and the rarefied phase $R_f \le R \le R_o$. Since $J\,R=r\,\partial r/\partial R = \frac{1}{2}\,\partial(r^2)/\partial R$, the current area is the reference area weighted by the volume ratio, and the boundary conditions give
\begin{equation}\label{Eq:App_Area_Condition}
    R_o^2 - (R_i + \delta)^2 = 2\int_{R_i}^{R_f}J_H\,R\,\mathrm{d}R + 2\int_{R_f}^{R_o}J_L\,R\,\mathrm{d}R.
\end{equation}
This area condition replaces the length condition of Eq. \ref{Eq:Bar_1D}. It is exact, and it is stated in terms of the volume ratio, which Section \ref{Sec:Phases} identified as the quantity that selects the phases.

\subsection{Equilibrium and jump conditions}

Within each phase, $\nabla\tilde{J}$ vanishes and $\tilde{J}$ minimizes the bulk energy, which then becomes a function of the two stretches,
\begin{equation}\label{Eq:App_Psi_Radial}
\begin{aligned}
    \Psi_{\mathrm{b}}(F_{RR},F_{\Theta\Theta};\kappa) ={}& \frac{\mu}{2}\left(F_{RR}^2+F_{\Theta\Theta}^2-2-2\ln J\right) + \frac{\kappa}{2}(\ln J)^2 \\
    &+ \min_{\tilde{J}}\Bigl[\Psi_{\mathrm{NC}}(\tilde{J})+c\,(J-\tilde{J})^2\Bigr],
\end{aligned}
\end{equation}
with the bulk modulus graded from the loaded surface by Eq. \ref{Eq:Bulk_Grading}, $\kappa(R) = \kappa_{\min} + (\kappa_{\max} - \kappa_{\min})(R - R_i)/(R_o - R_i)$. Unlike Eq. \ref{Eq:Psi_1D}, it does not depend on the volume ratio alone. With $P_{RR} = \partial\Psi_{\mathrm{b}}/\partial F_{RR}$ and $P_{\Theta\Theta} = \partial\Psi_{\mathrm{b}}/\partial F_{\Theta\Theta}$, the radial balance in the reference configuration reads
\begin{equation}\label{Eq:App_Radial_Equilibrium}
    \frac{\mathrm{d}P_{RR}}{\mathrm{d}R} = \frac{P_{\Theta\Theta} - P_{RR}}{R}.
\end{equation}
It is satisfied identically in the square, where the stress is uniform. At the front, the continuity of the displacement makes $r$, and with it $F_{\Theta\Theta}$, continuous, as required by the Hadamard condition of Eq. \ref{Eq:Hadamard}, and the continuity of the traction of Eq. \ref{Eq:Traction_Continuity} makes $P_{RR}$ continuous. Only $F_{RR}$ jumps.

\subsection{Driving force and kinetic relation}

Since only $F_{RR}$ jumps, the driving force of Eq. \ref{Eq:Driving_Force_Sharp} becomes
\begin{equation}\label{Eq:App_Radial_Driving_Force}
    f = [\![\Psi_{\mathrm{b}}]\!]-P_{RR}\,[\![F_{RR}]\!] = G_L-G_H, \qquad
    G(P_{RR},F_{\Theta\Theta};\kappa)=\Psi_{\mathrm{b}}-P_{RR}F_{RR},
\end{equation}
evaluated at the radial traction, the hoop stretch and the bulk modulus at the front. It is the counterpart of Eq. \ref{Eq:Driving_Force_1D}, with the Gibbs energy now a partial Legendre transform in the radial stretch at a fixed hoop stretch. The driving force measured by Eq. \ref{Eq:Driving_Force_Exact} contains, in addition, the line tension of the front. In the sharp description, the line tension $\Gamma$ is an interface energy per unit length, here taken from the measurement of Section \ref{Sec:Estimators_Annulus}, and the front moves according to 
\begin{equation}\label{Eq:App_Radial_Kinetics}
    \dot{R}_f=\Phi\Bigl(f-\frac{\Gamma}{R_f}\Bigr),
\end{equation}
with $V_N=\dot{R}_f$ by Table \ref{Tab:Correspondence}. 

The kinetic relation therefore acts on the net driving force, $f-\Gamma/R_f$, which is the bulk driving force of Eq. \ref{Eq:App_Radial_Driving_Force} reduced by the (surface) energy stored as the front lengthens. It is this net driving force that multiplies the front velocity in the dissipation. The reduction follows from the configurational force balance of a curved interface that carries energy \cite{Gurtin2000}, and it is absent from the sharp-interface theory of Abeyaratne and Knowles \cite{abeyaratne2006evolution} because there the phase boundary carries no energy. The driving force measured by Eq. \ref{Eq:Driving_Force_Exact} and used in the fits of Section \ref{Sec:Kinetic_Relation} is already this net driving force, since its hoop integral contains the line tension.

\subsection{Solution procedure}

In the square, the stress is a single unknown, determined by the length condition. In the annulus, its role is taken by the radial traction on the loaded surface, $P_{RR}(R_i)$, which also gives the reaction force. For a given displacement and front position, the inner traction is guessed, and the first-order system formed by $\partial r/\partial R = F_{RR}$ and Eq. \ref{Eq:App_Radial_Equilibrium} is integrated outward on the densified branch up to $R_f$. There, the integration continues on the rarefied branch with $r$ and $P_{RR}$ continuous. The inner traction is adjusted until $r(R_o) = R_o$, which is equivalent to Eq. \ref{Eq:App_Area_Condition}. The driving force at the front then follows from Eq. \ref{Eq:App_Radial_Driving_Force}, and the front is advanced by Eq. \ref{Eq:App_Radial_Kinetics}, as in Appendix \ref{App:Bar_Solver}. In the limit of a large radius, $F_{\Theta\Theta}\to1$, Eq. \ref{Eq:App_Area_Condition} reduces to the length condition of Eq. \ref{Eq:Bar_1D}, Eq. \ref{Eq:App_Radial_Equilibrium} gives a uniform stress, and the line tension vanishes.

\subsection{Kinematics of the circular front}

Differentiating Eq. \ref{Eq:App_Area_Condition} in time gives
\begin{equation}\label{Eq:App_Radial_Rate}
    (R_i+\delta)\,\dot{\delta} = R_f\,\dot{R}_f\,[\![J]\!] - \int_{R_i}^{R_o}\dot{J}\,R\,\mathrm{d}R.
\end{equation}
The integral collects the elastic change of the volume ratio within the phases. Neglecting it, the front velocity is
\begin{equation}\label{Eq:App_Radial_Velocity}
    V_N \approx \frac{(R_i+\delta)\,\dot{\delta}}{R_f\,[\![J]\!]},
\end{equation}
the counterpart of the kinematic requirement $\dot{\delta} = \gamma_TV_N$ of the square. In the square, a constant loading rate imposes a constant front velocity. In the annulus, the front must slow down as it moves outward, because the area it converts per unit advance, proportional to $R_f$, grows faster than the area swept by the inner surface per unit displacement, proportional to $R_i+\delta$.

Table \ref{Tab:Radial_Check} evaluates Eq. \ref{Eq:App_Radial_Velocity} for the annulus at $\Delta t = 1$, with the phases taken as uniform at the values of Table \ref{Tab:Phases} on loading, $J_H=0.290$ and $J_L=0.852$, and with $\delta$ obtained from Eq. \ref{Eq:App_Area_Condition} at each front position. Across the measurement window, the front velocity decreases by $28\%$, compared with the decrease of about $30\%$ observed in Section \ref{Sec:Kinetic_States}. At the middle of the window, Eq. \ref{Eq:App_Radial_Velocity} gives $2.85\times10^{-3}$, compared with the measured mean of $2.81\times10^{-3}$ in Table \ref{Tab:States}. The deceleration of the circular front, which elongates the clouds of kinetic states of the annulus in Fig. \ref{Fig:States}(c) and (d), is thus a consequence of compatibility alone, independent of the kinetic relation. 

\begin{table}[htbp]
\centering
\caption{Kinematics of the circular front at $\Delta t=1$ on loading, from Eqs. \ref{Eq:App_Area_Condition} and \ref{Eq:App_Radial_Velocity} with uniform phases, $J_H=0.290$, $J_L=0.852$ and $[\![J]\!]=0.562$.}
\label{Tab:Radial_Check}
\begin{tabular}{cccc}
\hline
$R_f$ & $\delta$ & $(R_i+\delta)/R_f$ & $V_N\;(\times10^{-3})$ \\
\hline
0.50 & 0.374 & 1.249 & 3.56 \\
0.75 & 0.502 & 1.003 & 2.85 \\
1.00 & 0.651 & 0.901 & 2.56 \\
\hline
\end{tabular}
\end{table}


\newpage
\FloatBarrier

\end{document}